\documentclass[5p,times,twocolumn]{elsarticle}

\journal{Future Generation Computer Systems}

\usepackage{microtype}
\usepackage{booktabs}
\usepackage[most]{tcolorbox}
\usepackage{multirow}
\usepackage{doi}
\usepackage{siunitx}
\DeclareSIUnit{\reqchain}{\text{request chains per second}}

\usepackage{algorithm}
\usepackage{algpseudocode}
\algnewcommand{\Spawn}{\textbf{spawn async }}
\algnewcommand{\Await}{\textbf{await }}

\usepackage{amsmath}
\DeclareMathOperator*{\argmax}{arg\,max}

\newcommand{\ballnumber}[1]{%
  \tikz[baseline=(myanchor.base)]
  \node[circle,fill=.,inner sep=1pt] (myanchor)
  {\color{-.}\bfseries\footnotesize #1};%
}

\usepackage{url}

\newfloat{codeblock}{htbp}{myc}
\floatname{codeblock}{Listing}

\definecolor{codebg}{rgb}{0.97, 0.97, 0.98}
\definecolor{codeframe}{rgb}{0.75, 0.75, 0.75}
\definecolor{codegreen}{rgb}{0.18, 0.55, 0.34}
\definecolor{codeblue}{rgb}{0.00, 0.35, 0.75}
\definecolor{codered}{rgb}{0.75, 0.20, 0.20}
\definecolor{codepurple}{rgb}{0.45, 0.20, 0.65}
\definecolor{codegray}{rgb}{0.55, 0.55, 0.55}

\newcommand{\boxfont}{%
  \fontfamily{phv}\fontseries{m}\selectfont
}

\newtcolorbox{insightbox}{
  enhanced,
  colback=gray!5,
  colframe=orange,
  boxrule=0.4pt,
  leftrule=2.5pt,
  sharp corners,
  fontupper=\boxfont\fontsize{9}{11.5}\selectfont,
  fonttitle=\boxfont\fontseries{b}\fontsize{9}{11}\selectfont,
  coltitle=orange!80!black,
  title=Insight:,
  attach title to upper={\ },
  left=8pt, right=6pt, top=5pt, bottom=5pt,
}

\usepackage{xspace}
\newcommand{\toolname}{Magnet\xspace{}}

\newif\ifrevision
\revisionfalse

\ifrevision
\AtBeginDocument{%
    \addtolength{\paperwidth}{20mm}%
    \addtolength{\hoffset}{10mm}%
    \setlength{\pdfpagewidth}{\paperwidth}%
}
    \usepackage{soul}
    \usepackage{marginnote}

    \definecolor{revblue}{HTML}{24558A}
    \definecolor{revyellow}{HTML}{FFF2AC}
    \sethlcolor{revyellow}

    \newcommand{\rev}[1]{\hl{#1}}

    \newcommand{\revlabel}[1]{%
        \marginnote{%
            \setlength{\fboxsep}{5.0pt}%
            \fcolorbox{revblue}{revblue!8}{%
                \sffamily\footnotesize\bfseries
                \textcolor{revblue}{#1}%
            }%
        }%
    }
\else
    \newcommand{\rev}[1]{#1}
    \newcommand{\revlabel}[1]{}
\fi

\begin{document}

\begin{frontmatter}

\title{Magnet: Cache-Aware Push\&Pull Scheduling for Serverless Inference Services}

\author[unipi]{Valerio Besozzi\corref{cor1}}
\ead{valerio.besozzi@phd.unipi.it}
\cortext[cor1]{Corresponding author}

\author[eth]{Marcin Copik}

\author[eth]{Tiancheng Chen}

\author[unipi]{Patrizio Dazzi}

\author[unipi]{Marco Danelutto}

\author[eth]{Torsten Hoefler}

\affiliation[unipi]{
  organization={Department of Computer Science, University of Pisa},
  addressline={Largo Bruno Pontecorvo 3},
  city={Pisa},
  postcode={56127},
  state={PI},
  country={Italy}
}

\affiliation[eth]{
  organization={Scalable Parallel Computing Laboratory (SPCL), ETH Zürich},
  addressline={Andreasstrasse 5},
  city={Zürich},
  postcode={8050},
  country={Switzerland}
}

\begin{abstract}
Serverless computing offers elastic scaling and resource efficiency, making it an attractive execution model for highly variable and bursty cloud applications. However, its rigid event-driven invocation model limits its viability for modern, complex, and compute-intensive applications that benefit from state-aware scheduling. To bridge this gap, we present \toolname{}, a novel scheduling framework built on workload-agnostic primitives. \toolname{} introduces a hybrid push\&pull scheduling model to maximize continuous resource utilization, alongside a pluggable cache-affinity routing abstraction that enables fine-grained, state-aware request routing. Because these primitives are workload-agnostic, they can be applied to diverse applications. We first specialize \toolname{} for Large Language Model (LLM) inference, a highly demanding use case that exposes the scheduling limitations and cache inefficiencies of standard Function-as-a-Service (FaaS) platforms. We further demonstrate its generality by evaluating \toolname{} on two additional stateful workloads.
\revlabel{R2.M5}%
Our evaluation demonstrates that \toolname{} reduces time-to-first-token by up to \rev{$26.55\%$} over a specialized LLM router, cuts end-to-end latency by $91.5\%$ at \rev{$100$~req/s} over push-only invocation in a serverless coordination service, and improves cache-hit ratio by $1.6$--$2.7\times$ in a social network microservice, all while preserving standard FaaS semantics.
\end{abstract}

\begin{keyword}
serverless computing \sep
FaaS \sep
serverless scheduling \sep
LLM inference \sep
cache-aware routing \sep
cloud computing
\end{keyword}

\end{frontmatter}

\section{Introduction}
Over the last decade, serverless computing has become an emergent paradigm for cloud applications that require elastic scaling, on-demand performance, and efficient utilization of idle cluster resources~\cite{2021rfaas}, with applications ranging from data processing~\cite{10.1145/3318464.3389758,234886} and scientific computing~\cite{chard2020funcx,copik2024disagg} to machine learning~\cite{10.5555/3433701.3433792, 10.1145/3448016.3459240} and parallel workloads~\cite{copik2022fmi,barcelona2025burst}.
Today, \textit{Large Language Models (LLMs)} have emerged as one of the most resource-demanding classes of workloads, becoming a dominant consumer of GPU resources in both HPC and cloud clusters.

\begin{figure}[t]
	\centering
	\includegraphics[width=0.70\linewidth]{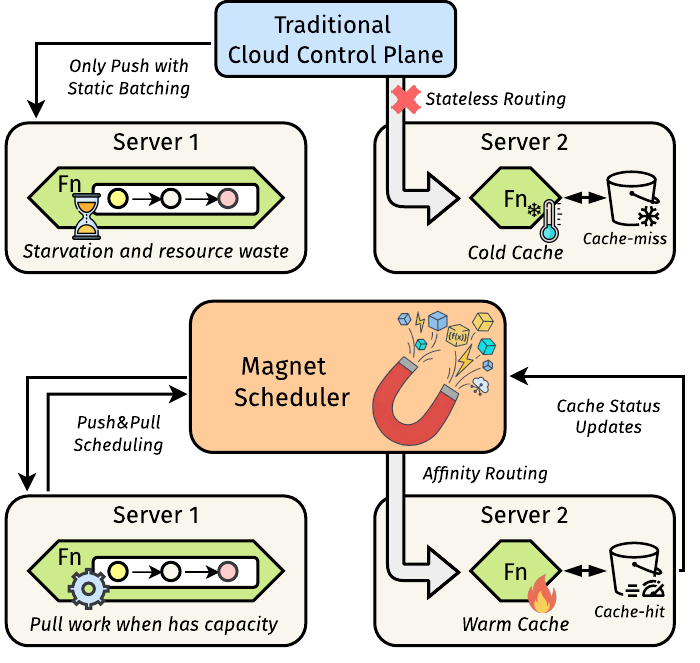}
  \caption{Two key limitations of current serverless platforms: starvation under push-only scheduling (Server 1), lack of affinity routing (Server 2). \toolname{} extends FaaS scheduling to address these significant and unresolved limitations.}
  \vspace{-1.7em}
  \label{fig:serverless_limitations}
\end{figure}

Serverless computing appears attractive for LLM inference: demand is bursty, users do not provision GPUs, and individual requests are short-lived.
Yet, existing serverless schedulers are fundamentally mismatched to GPU-resident, memory-intensive workloads (Figure~\ref{fig:serverless_limitations}).
While significant effort has addressed cold-start overheads and scalability~\cite{fu2024serverlessllm,yu2026lambdascaleenablingfastscaling,lou2025hydraserveminimizingcoldstart,11169657}, large model sizes are far from the only obstacle: the demands of continuous batching~\cite{280922} and KV-cache affinity~\cite{305212} exacerbate the traditional weak points of serverless scheduling.
Indeed, traditional serverless schedulers see each function as busy or idle: a binary signal that cannot capture the continuously varying utilization of a GPU processing dozens of concurrent prefill and decode streams.
Furthermore, stateless scheduling works well for independent requests and not for continuous workloads, where functions maintain performance-critical GPU-resident state and occupancy changes at every iteration.
As such, while inference workloads with variable demand may be ideal theoretical candidates for serverless, they struggle to achieve high performance and GPU utilization in practice (Section~\ref{sec:background}).

\begin{figure}[t]
	\centering
    \includegraphics[width=0.90\linewidth]{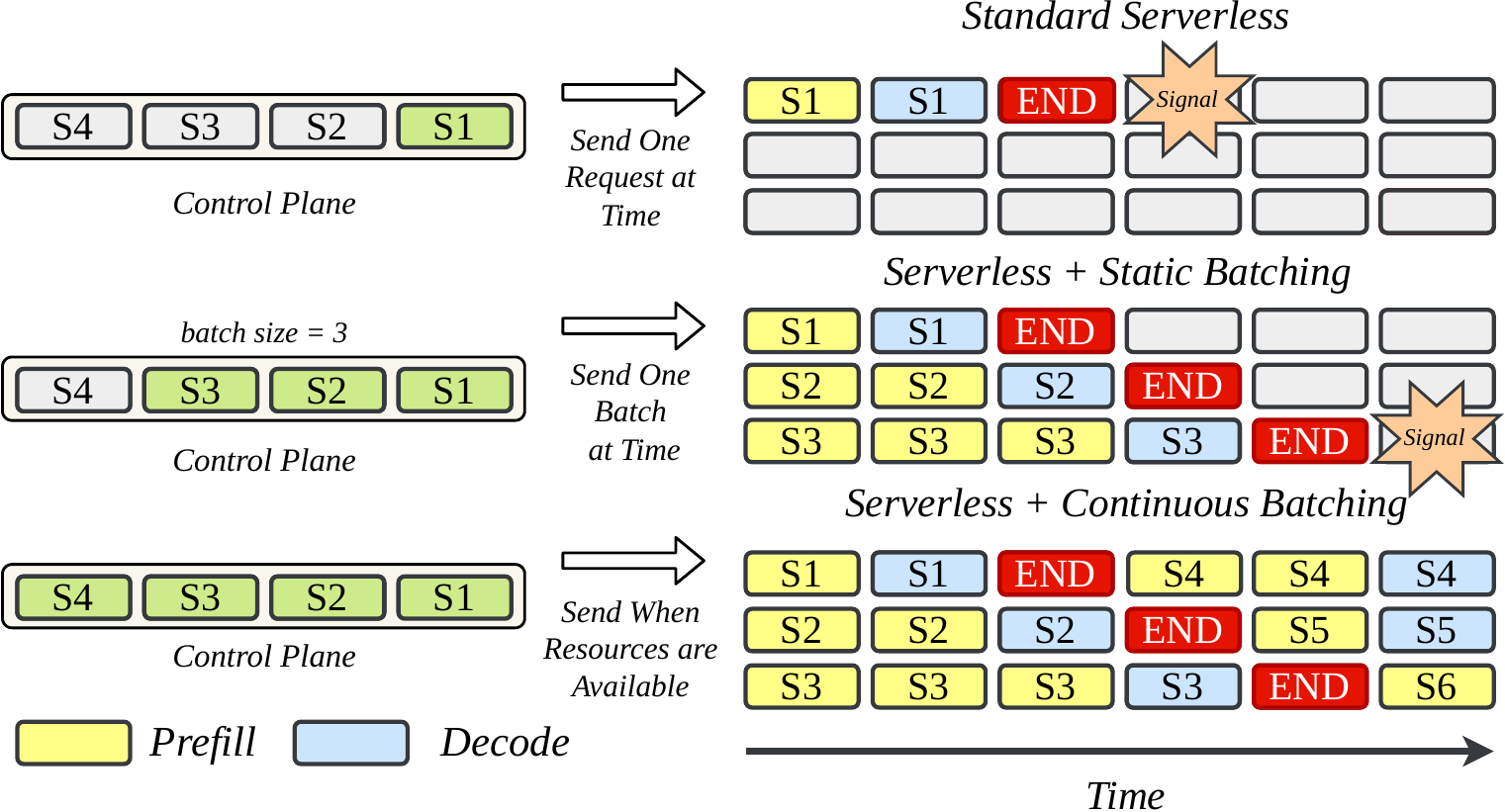}
	\caption{Differences across batching strategies: standard FaaS, serverless equipped with queue batching, and continuous batching in LLMs.}
	\label{fig:batching_strategies}
\end{figure}

Although both industry and academia have designed systems that optimize LLM inference performance, their techniques often remain unused in the serverless context.
Continuous batching is incompatible with the scheduling visibility and invocation semantics of current FaaS platforms, where batching relies on queues with timeout or size thresholds (Figure~\ref{fig:batching_strategies}), and the control plane cannot observe fine-grained GPU capacity.
This clearly contradicts the requirements of continuous batching in LLM inference, where \emph{the function itself} knows when and how much additional work it can absorb based on current GPU utilization.
Similarly, affinity scheduling in serverless has primarily been limited to storage-backed caching~\cite{10.14778/3407790.3407836}, or locality hints~\cite{10.1145/3552326.3567496} and sticky sessions~\cite{10.1145/3698038.3698567}, both assuming that locality maps a request to at most one server.
However, LLM workloads exhibit \emph{fractional} and \emph{dynamic} affinity: KV-cache benefit depends on the prefix length resident in GPU memory, which grows with multi-turn conversations, shrinks with evictions under GPU memory pressure, and may be partially present across multiple instances.

These issues can be addressed through an LLM-focused redesign of the serverless platform. 
However, such an approach would not generalize to other workload classes, and cannot integrate into existing FaaS platforms.
\revlabel{R4.1}%
\rev{Rather than building yet another specialized system, we introduce} \toolname{}\footnote{\toolname{} is available at \url{https://github.com/DispersaLab/Magnet}.}\rev{, proposing two minimal, workload-agnostic primitives, namely\textit{ hybrid push\&pull scheduling} and \textit{pluggable cache-affinity routing}.
The former extends the traditional push-based invocation with a \emph{pull-based} mechanism, allowing instances to continuously admit work according to their available capacity.
The latter enables application-specific placement decisions through \emph{pluggable} affinity functions, which rank instances for each incoming request using state reported to the control plane.}
While the benefits of \toolname{} are particularly evident for LLM inference (Section~\ref{sec:eval}), the proposed primitives remain reusable for stateful workloads such as coordination services~\cite{10.1145/3625549.3658661} and data analytics~\cite{10.1145/3587135.3592195}. 
We prove their generality on two additional workloads (Section~\ref{sec:other_workloads}).

Serverless platforms already reuse warm instances with resident state, recognizing that applications are rarely truly ephemeral or stateless.
\toolname{} makes this explicit by letting functions expose state and capacity for routing decisions, while preserving FaaS semantics for other applications.
Building on these principles, we make the following contributions:
\begin{itemize}
  \item A systematic characterization of LLM inference under serverless constraints, quantifying the GPU and performance cost of two key limitations: incompatibility with continuous batching and lack of KV-cache-aware routing.
  \item A hybrid push\&pull invocation model that preserves the FaaS semantics while allowing function instances to continuously pull work as capacity becomes available, enabling efficient resource utilization.
  \item A pluggable cache-affinity scheduling abstraction that lets applications define custom affinity functions for routing based on application-specific state, decoupling scheduling logic from any single workload type.
  \item A comprehensive evaluation of \toolname{} across LLM inference (Section~\ref{sec:eval}) and two stateful serverless workloads (Section~\ref{sec:other_workloads}).
\end{itemize}

\section{Understanding LLM Performance in FaaS}
\label{sec:background}
To understand the viability of serverless for LLM inference, we systematically evaluate the performance implications of adapting high-performance LLM serving to the constraints of the serverless execution model and current FaaS invocation semantics. %
We investigate two fundamental questions:

\textbf{RQ1:} 
\textit{What performance degradation occurs when serverless constraints force the use of static batching?}

\textbf{RQ2:} 
\textit{How much does performance degrade when requests are redirected to servers lacking cached state?}

\subsection{Experimental Setup}
\label{subsec:setup}
\paragraph{Platform}
Experiments were conducted on the Alps supercomputer (Clariden and Daint partitions), with nodes interconnected via Slingshot-11, each equipped with four NVIDIA GH200 superchips (855~GB unified memory, four 72-core ARM Neoverse~V2 @ 3.1~GHz CPUs).

\paragraph{Software}
Experiments used a Python inference server based on  \textit{vLLM}~\cite{10.1145/3600006.3613165} (v0.12.0), modeling serverless execution with different batching policies.
\revlabel{R2.G2}%
\rev{An artifact is provided with all the configurations used in the experiments presented in this work.}

\paragraph{Metrics}
\revlabel{R2.M4}%
\rev{
Latency and \textit{Time-To-First-Token (TTFT)} are measured from request dispatch. Where dispatch delays from the load generators are non-negligible, we report scheduled latency, measured from the intended arrival time. \textit{Time-Per-Output-Token (TPOT)} corresponds to  the average inter-token latency after the first token. Finally, we report the KV-cache hit rate as $H = 100 \cdot C/P$, where $C$ and $P$ are the total numbers of cached and prompt tokens across all serving instances, respectively.
}

\subsection{Continuous Batching vs Static Batching}
\label{subsec:cbvssb}

\begin{figure}[tb]
	\centering
	\includegraphics[width=0.99\linewidth]{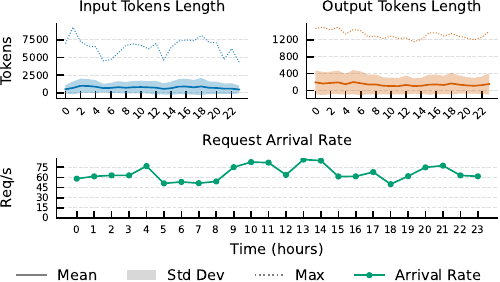}
    \caption{Input/output token distributions (top) and request arrival rates (bottom) for the 24-hour workload trace in the saturation scenario. The 24-hour structure captures diurnal load variation typical of production LLM services. In Poisson generation, each time window reflects the average request rate of that interval.}
	\label{fig:trace}
\end{figure}

First, we quantify the performance difference between \textit{Continuous Batching (CB)} and \textit{Static Batching (SB)}, the latter modeling traditional FaaS invocation semantics.
We used \textit{Qwen/Qwen2.5-1.5B}, whose small footprint enables high request volumes and clear saturation effects.
We generated a 24-hour workload trace from \textit{ServeGen}~\cite{xiang2025servegenworkloadcharacterizationgeneration}, based on production workloads from Alibaba Cloud, using the \textit{m-mid} profile scaled to a peak arrival rate of $100$~req/s (saturated load for our GPU).
We evaluate the trace with two request generation methods: controlled Poisson arrivals via \textit{GuideLLM}~\cite{guidellm2024}, which isolates the effect of varying load intensity on batching behavior, and trace replays, which validate observations under realistic bursty patterns.
For Poisson generation, we split the day into 24 one-hour windows and model each as a piecewise Poisson process using its average arrival rate.
Prompts were generated synthetically from the trace's input/output token length distributions, excluding the top 1\% to match the model context length.
Figure~\ref{fig:trace} shows the workload structure.
Each window was executed for \SI{240}{\second}, after a \SI{30}{\second} warm-up, and repeated 5 times.
In CB, we set the maximum batch size to \num{262144} input tokens, empirically selected to maximize GPU utilization.
In SB, we evaluate the two serverless batch triggers: reaching a token limit or a batch timeout. We tested timeouts of \SI{125}{\milli\second}, \SI{250}{\milli\second}, and \SI{500}{\milli\second}, and batch-size limits of \num{65536}, \num{131072}, and \num{262144} input tokens.

\begin{figure*}
	\centering
	\includegraphics[width=0.95\linewidth]{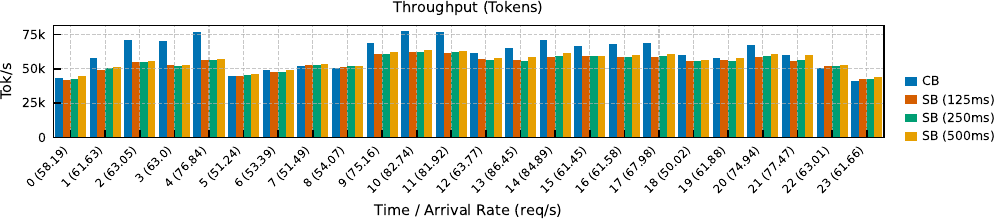}
	\caption{Per-window token throughput (input/output) across batching strategies.}
	\label{fig:tok_stat_vs_cont}
\end{figure*}

\subsubsection{Poisson Generation} We focus on the saturation scenario with \num{262144} max input tokens per batch; under lower load, all policies achieved comparable throughput while SB incurred higher latency.
Under saturation, SB operates near the token capacity, making it---rather than the timeout---the primary bottleneck (Figure~\ref{fig:tok_stat_vs_cont}).
The \SI{500}{\milli\second} policy performs slightly better than \SI{125}{\milli\second}: at high arrival rates, short timeouts may occasionally trigger the dispatch of near-full batches, whereas longer timeouts allow batches to fill more effectively without reducing throughput.
{\reversemarginpar\revlabel{R2.M2}}%
\rev{CB outperforms all SB configurations, achieving $64.77$~req/s with $2.61$~s average latency, compared to SB's best of $54.99$~req/s ($-15\%$ throughput) and $8.86$~s latency ($+239\%$).
Unlike CB, SB incurs substantial dispatch delays, resulting in scheduled latencies of $25.22$--$27.79$~s.}
The difference is most pronounced in windows with high arrival rates or long input prompts, where SB must wait for the entire batch to complete before admitting new work, whereas CB immediately reuses freed resources.

A detailed per-window analysis reveals that CB achieves near-zero queue times but exhibits longer-tail inference times (high P90/P99): vLLM's chunked prefill and preemption mechanisms cause internal scheduling delays during the decode phase that are absorbed into per-request latency, explaining its higher variance compared to SB.
Nevertheless, CB's reliance on a persistent, asynchronous execution loop makes it incompatible with current FaaS invocation semantics, reinforcing the need for batching strategies tailored to serverless inference.

\subsubsection{Trace Replay}
\revlabel{R4.1}%
\rev{To characterize batch-level inefficiencies, we replay the 18:00--22:00 interval of the saturation trace using its intended arrival schedule, injecting a} \SI{15}{\milli\second} \rev{invocation delay in SB runs to simulate serverless warm-start overhead.}
We fix the SB batch-size limit to \num{262144} tokens. Smaller batches exhibited rapidly increasing end-to-end latency due to queue buildup, making them impractical for this workload.
\rev{The main inefficiency is intra-batch imbalance. The gap between first and last request completion is $4.72$--$5.38$~s across timeout configurations, exceeding $90\%$ of the mean batch duration.}
In contrast, inter-batch idle time is only $150$--$345$~ms, indicating that the bottleneck is synchronous batch execution rather than inter-batch dispatch overhead---an inefficiency that cannot be eliminated by tuning batch parameters.
SB achieves higher GPU utilization than CB ($70$--$73\%$ vs. $61\%$), as its larger, denser batches sustain higher computational intensity.
Yet, it cannot admit new work until batch completion, so higher utilization does not translate into higher throughput.

\subsubsection{Scaling}
We evaluate CB and SB scaling under Poisson arrivals, fixing SB to a \SI{500}{\milli\second} timeout and \num{262144} token limit (Table~\ref{tab:gpu_scaling_performance}). 
\revlabel{R2.M2}%
\rev{Here, SB models invocation-level concurrency, allowing us to quantify how FaaS scaling can compensate for the lack of continuous work admission.}
CB already saturates throughput on a single GPU ($64.77~\text{req/s}$), with four GPUs improving it by only $+0.20\%$.
Conversely, SB gains $+17.71\%$ with two GPUs, reaching $64.73$~req/s and nearly matching the throughput of CB on a single GPU.
With a single GPU, SB's bottleneck is batch blocking rather than batch formation.
Additional GPUs shorten per-instance queues and accelerate batch turnover, \rev{reducing scheduled latency from $25.22$~s to $5.18$~s with two GPUs.}
Accordingly, scaling to four GPUs reduces SB queue time by $85.85\%$, from $3568$ to $505$~ms.
Yet \emph{four} GPUs are needed for SB to merely approach the mean latency of CB with a \emph{single} GPU.

\begin{insightbox}
    Scaling out function instances only partially mitigates static batching penalties and requires substantial overprovisioning to approach continuous batching. %
\end{insightbox}

\begin{table}[t]
	\centering
	\footnotesize
	\setlength{\tabcolsep}{2.5pt}
    \caption{Weighted-average throughput, request latency, and scheduled latency across all trace windows for CB and SB. $M \pm SD$ across runs.}
	\begin{tabular}{lcccc}
		\toprule
		\textbf{Strategy} & \textbf{Req/s}      & \textbf{Tok/s}                   & \textbf{Lat. (s)}   & \rev{\textbf{S. Lat. (s)}} \\
		                  & \textit{(vs 1 GPU)} & \textit{(vs 1 GPU)}              & \textit{(vs 1 GPU)} & \textit{(vs 1 GPU)} \\
		\midrule 
		CB (1 GPU)        & $64.77 \pm 0.02$    & $61.58\text{k} \pm 0.27\text{k}$ & $2.61 \pm 0.07$    & $2.63 \pm 0.09$ \\
		\addlinespace
		CB (2 GPUs)       & $64.88 \pm 0.01$    & $63.84\text{k} \pm 0.23\text{k}$ & $1.02 \pm 0.02$    & $1.02 \pm 0.02$ \\
		                  & \textit{(+0.17\%)}  & \textit{(+3.67\%)}               & \textit{(-60.92\%)} & \textit{(-61.22\%)} \\
		\addlinespace
		CB (4 GPUs)       & $64.90 \pm 0.00$    & $64.81\text{k} \pm 0.18\text{k}$ & $0.71 \pm 0.01$    & $0.71 \pm 0.01$ \\
		                  & \textit{(+0.20\%)}  & \textit{(+5.25\%)}               & \textit{(-72.80\%)} & \textit{(-73.00\%)} \\
		\midrule
		SB (1 GPU)        & $54.99 \pm 0.45$    & $55.85\text{k} \pm 0.38\text{k}$ & $8.86 \pm 0.11$    & $25.22 \pm 0.82$ \\
		\addlinespace
		SB (2 GPUs)       & $64.73 \pm 0.04$    & $65.68\text{k} \pm 0.34\text{k}$ & $5.08 \pm 0.09$    & $5.18 \pm 0.10$ \\
		                  & \textit{(+17.71\%)} & \textit{(+17.60\%)}              & \textit{(-42.66\%)} & \textit{(-79.46\%)} \\
		\addlinespace
		SB (4 GPUs)       & $64.82 \pm 0.07$    & $65.39\text{k} \pm 0.50\text{k}$ & $3.26 \pm 0.05$    & $3.26 \pm 0.05$ \\
		                  & \textit{(+17.88\%)} & \textit{(+17.08\%)}              & \textit{(-63.21\%)} & \textit{(-87.07\%)} \\
		\bottomrule
	\end{tabular}
	\label{tab:gpu_scaling_performance}
\end{table}

\subsection{Impact of KV-cache-aware Routing}
\label{subsec:kv-cache}
\begin{figure}
	\centering
	\includegraphics[width=0.83\linewidth]{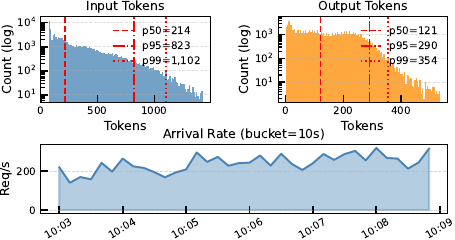}
	\caption{Characterization of the trace used in the routing policies comparison.}
	\label{fig:kv-cache-trace}
\end{figure}

To quantify the cost of stateless scheduling in serverless LLM inference, where routing decisions disregard KV-cache
locality, we compare three routing strategies.
In the first routing scenario (\emph{Cache Aware}), vLLM Router~\cite{vllm_router} with its cache-affinity policy heuristically estimates per-instance KV-cache state to maximize cache hits. In the second (\emph{Serverless}) scenario, requests are distributed uniformly, modeling stateless scheduling. In the third (\emph{Always Miss}) scenario, requests are routed uniformly to all servers except the one that previously served the conversation.
We used \textit{openai/gpt-oss-20b}, which fits on a single GPU and incurs sufficient prefill cost to make cache reuse measurable, and deployed it across four nodes, each using a single GPU.
{\reversemarginpar\revlabel{R2.Q1}}%
\rev{We replayed the 10:03--10:09 range of the ServeGen trace (\textit{m-mid} profile), selected for its increasing arrival rate, with a peak target arrival rate of $300$~req/s} (Figure~\ref{fig:kv-cache-trace}).
Since the ServeGen trace includes request arrival rates but not the prompts, we generate them from the multi-turn \textit{ChatAlpaca} dataset~\cite{ChatAlpaca}, mapping conversation turns to trace timestamps and interleaving new conversations with follow-up turns that become eligible after a sampled inter-turn delay, with output lengths matching dataset responses. 
{\revlabel{R2.Q1}}%
\rev{The resulting workload consists of $86{,}493$ requests over approximately $360$ seconds, corresponding to a mean arrival rate of $240.26~\text{req/s}$.}
Each experiment was repeated 10 times.

\begin{table}[t]
    \footnotesize
    \centering
    \setlength{\tabcolsep}{1.1pt}
    \caption{Performance across routing strategies. $M \pm SD$ across runs.}
    \begin{tabular}{lccccc}
        \toprule
        \textbf{Strategy} & \textbf{Req/s} & \textbf{TTFT (ms)} & \textbf{Lat. (s)} & \textbf{LIR} & \rev{\textbf{Hit (\%)}} \\
        \midrule
        Cache Aware & $235.03 \pm 0.36$ & $254.23 \pm 29.94$   & $2.66 \pm 0.07$ & $1.282$ & $56.35 \pm 0.14$ \\
        Serverless     & $230.35 \pm 2.08$ & $1116.32 \pm 191.67$ & $4.31 \pm 0.24$ & $1.006$ & $34.74 \pm 0.08$ \\
        Always Miss    & $228.68 \pm 2.29$ & $1479.79 \pm 412.33$ & $4.80 \pm 0.48$ & $1.004$ & $27.90 \pm 0.05$ \\
        \bottomrule
    \end{tabular}
    \label{tab:routing_strategies}
\end{table}

\textit{Cache Aware} provides the best overall performance (Table~\ref{tab:routing_strategies}), \rev{with a TTFT of $254.23$~ms, while \textit{Serverless} and \textit{Always Miss} incur $4.4\times$ and $5.8\times$ the TTFT}, respectively, as prefix reuse avoids redundant prefill computation.
End-to-end latency follows the same trend, increasing by $62.0\%$ and $80.5\%$ over \textit{Cache Aware} for the \textit{Serverless} and \textit{Always Miss} scenarios, respectively.
\revlabel{R2.M4}%
\rev{The smaller gap in request latency between \textit{Serverless} and \textit{Always Miss} suggests that the main penalty is the absence of deliberate cache hits; under uniform routing, some requests still land on instances holding relevant state by chance, as reflected by the higher cache-hit ratio ($34.74\%$ vs. $27.90\%$).}

\textit{Cache Aware} concentrates requests unevenly across instances, introducing load imbalance. We quantify
this using the \textit{Load Imbalance Ratio (LIR)}, defined as the maximum instance load divided by the average.
\rev{Measured in requests, \textit{Cache Aware} yields an LIR of $1.282$, compared to $1.006$ for \textit{Serverless}. When measured in total tokens (input/output), the LIR is $1.019$ for \textit{Cache Aware}, versus $1.007$ and $1.006$ for \textit{Serverless} and \textit{Always Miss}, respectively.}
This imbalance is inherent to the routing policy. Indeed, by favoring instances likely to cache a larger portion of the prefix, prefill cost decreases, and per-request latency improves, justifying a non-uniform distribution.

\begin{insightbox}
Stateless scheduling in serverless LLM inference increases TTFT to \rev{$4.4\times$} that of cache-aware routing, due to the loss of KV-cache locality and redundant prefill.
\end{insightbox}

\section{Serverless Scheduling with \toolname{}}
\label{sec:implementation}
Current FaaS platforms present a fundamental tension for workloads such as LLM serving.
Improving resource utilization requires maintaining high GPU occupancy, while reducing request latency requires preserving cache locality across invocations.
\revlabel{R4.1}%
\rev{We argue that the mismatch lies in FaaS scheduling visibility and invocation semantics, rather than in the serverless execution model itself.}
\rev{Push-based scheduling preserves event-driven invocation and allows the control plane to manage instance activation and scaling.
However, invocation-level batching prevents instances from admitting new work until the \emph{entire} batch completes, leaving resources underutilized.
In contrast, pull-based scheduling could enable continuous work admission and backpressure, but does not inherently support the instance activation and scaling mechanisms of traditional FaaS.}

\toolname{} resolves this tension with three mechanisms.
First, we propose a \textbf{hybrid push\&pull} approach combining the strengths of both models (Section~\ref{subsec:hybrid_push_and_pull}).
\rev{An initial push activates an instance, which subsequently pulls additional work as capacity becomes available, preserving the invocation semantics but enabling continuous work admission.}
Second, we extend the control plane with \textbf{cache-aware routing}, directing requests to instances holding relevant cached state, reducing redundant computation and data movement (Section~\ref{subsec:cache_affinity_scheduling}).
Third, since the exact semantics of \emph{function affinity} vary across applications, the control plane supports \textbf{pluggable, application-specific policies}, preserving system generality while enabling specialization for demanding workloads such as LLM serving (Section~\ref{sec:scheduling-llms}).

Concretely, we encapsulate our scheduling approach into three extension points:
\begin{enumerate}
	\item A \emph{readiness notification} API that allows functions to signal when they can accept additional work;
	\item A \emph{cache state reporting} API that allows functions to communicate their cache contents to the scheduler;
	\item A \emph{pluggable affinity function} interface that allows applications to define custom cache-aware routing logic.
\end{enumerate}
When applications do not use these extensions, the system falls back to traditional FaaS scheduling with discrete batches and cache-agnostic load balancing, ensuring backward compatibility.

\begin{figure}
	\centering
	\includegraphics[width=0.99\linewidth]{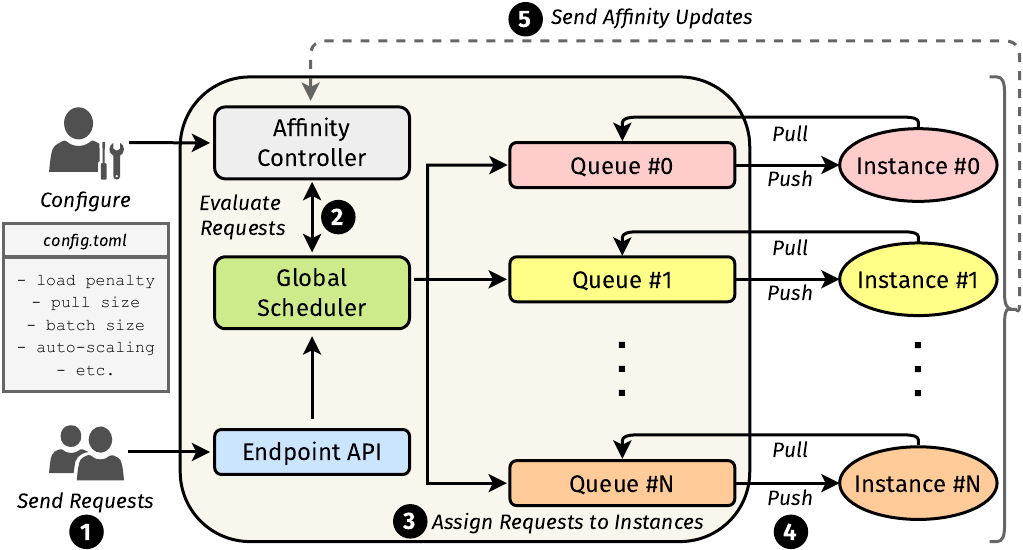}
	\caption{Serverless control plane extended with \toolname{}.}
	\label{fig:architecture_abstraction}
\end{figure}

\subsection{Architecture Overview}
\label{subsec:architecture}
We present \toolname{} by following the path of a request (Figure~\ref{fig:architecture_abstraction}).
\toolname{} exposes an HTTP \emph{Endpoint API} that receives client requests  (\ballnumber{1}) and acts as a reverse proxy between clients and serving instances. 
Incoming requests are handed to the \emph{Global Scheduler}. After receiving a request, it consults the \emph{Affinity Controller} (\ballnumber{2}), which computes per-instance affinity scores via the user-provided affinity function.
Based on these scores, the Global Scheduler routes the request to the selected warm instance (\ballnumber{3}), maintaining per-instance queues and executors that govern the batch dispatch cycle.

\paragraph{Routing Policies}
\toolname{} supports by default round-robin and least-loaded  routing, and applications can provide custom policies via pluggable affinity functions.
The scheduler maintains an \emph{active cost counter} for each warm serving instance. The interpretation of the request cost is application-defined and determined by the affinity function (e.g., input/output tokens for LLM serving).
When scheduling a request, the affinity function returns both the affinity score for each candidate warm instance and the request cost. The scheduler atomically adds this cost to the selected instance upon admission and subtracts it upon completion, yielding an estimate of instance load.

\paragraph{Function Instance}
Each function wraps an application backend and exposes a traditional FaaS interface extended with the pull logic (\ballnumber{4}).
\revlabel{R4.1}%
\rev{Function instances receive requests either by push invocation or by pulling them from} \toolname{}. \rev{Request responses are streamed back to} \toolname{} \rev{via a dedicated completion endpoint, which forwards chunks to clients as they arrive, enabling a fully asynchronous response path.}
In addition, function instances can report application-defined backend events, such as cache updates, to the Affinity Controller (\ballnumber{5}). \rev{These can be used to inform routing and scaling decisions.}

\begin{codeblock}[htbp]
\begin{lstlisting}[language=Python,basicstyle=\ttfamily\scriptsize]
def function_handler(requests: List[Request]):
    pending = set([do_work(req) for req in requests])
    response = Response()
    capacity = 0
    while pending:
        done, pending = wait_work(pending)
        response.reply(done)
        capacity = work_capacity(done, capacity)
        new_requests = faas_system.request_work(capacity)
        pending.update([do_work(req) for req in new_requests])
    return
\end{lstlisting}
	\caption{Pseudocode for the \emph{pull} function abstraction.}
	\label{lst:scheduling_pseudocode}
\end{codeblock}

\subsection{Hybrid Push\&Pull Scheduling}
\label{subsec:hybrid_push_and_pull}
A serverless function using pull-based scheduling differs only slightly from a typical function (Listing~\ref{lst:scheduling_pseudocode}).
The abstract \texttt{work\_capacity} function represents application-specific logic that determines how
many new requests the function can accept, e.g., based on the current GPU load for LLM serving
and queue size for serverless ZooKeeper~\cite{10.1145/3625549.3658661}.
The instance pulls work via \texttt{request\_work} as capacity becomes available and streams completed responses back to the scheduler~\cite{lambdastreaming,azurestreaming,workersstreaming}.

\paragraph{Push Logic} 
The Global Scheduler implements and governs push-based dispatching.
When a function instance is idle, its associated executor waits until at least one request is enqueued, then enters a batching loop: it pulls requests from the per-instance queue up to a configurable \texttt{push\_batch\_size} or until a \texttt{push\_batch\_timeout} deadline expires, whichever comes first.
The batch is forwarded to the function instance via a \texttt{POST /push} REST call carrying each request's identifier and payload. 
As results become available, the function instance streams responses to the Global Scheduler via \texttt{POST /api/complete/\{request\_id\}}. %
Once the instance has drained its queue and all in-flight requests have completed, it notifies the scheduler via \texttt{POST /api/ready/\{backend\_id\}}, starting the next push cycle.
 
\paragraph{Pull Logic} 
The pull logic is implemented on the instance side.
When an instance receives a batch, it enqueues all requests into a local pending queue and concurrently starts pulling additional work; when capacity allows, the instance dequeues the next request and invokes the processing function. 
The instance repeatedly issues pull requests to the scheduler via \texttt{POST /api/pull/\{backend\_id\}}, receiving up to \texttt{pull\_batch\_size} requests.
If no requests are available, the scheduler uses long polling in order to avoid busy waiting, holding the connection open until a new request arrives or a timeout expires.
As previously submitted requests are completed, resources are progressively freed, enabling the instance to continuously process new requests from the pending queue, subject to the function's concurrency limits.

\subsection{Cache-Aware Routing}
\label{subsec:cache_affinity_scheduling}
Similar to Palette~\cite{10.1145/3552326.3567496}, we assume that cache entries produced by a function execution are retained on the function instance until evicted or the instance is terminated.
We extend this model by explicitly tracking cache evictions, which is necessary for workloads like LLM inference where memory pressure requires frequent pruning.
The exact nature of affinity varies between applications, ranging from simple sticky sessions to highly dynamic environments where multiple nodes hold different cached state (e.g., different prompt prefixes in a KV cache).
We propose to solve the serverless scheduling problem with a serverless solution: applications define minimalistic functions that compute affinity scores from the cache state reported by serving instances, and the control plane invokes them dynamically at decision time to route each request.
As with traditional serverless functions, users are billed for the additional time and space required to perform scheduling adjusted to their application's needs.

\paragraph{Pluggable Cache-Affinity Functions}
In \toolname{}, affinity functions are lightweight WebAssembly components implementing an interface defined in \textit{WIT (WebAssembly Interface Type)} and executed by an embedded runtime.
\revlabel{R4.1}%
Each affinity function exports the following entry points:
\begin{itemize}
    \item \rev{\texttt{init} is invoked once after instantiation and lets the affinity function eagerly build expensive internal state, so that the first routing decision pays no cold-start cost.}
    \item \rev{\texttt{score-instances} is invoked for every incoming request. It receives the request headers and body together with the active cost of each serving instance, and returns per-instance affinity scores and request costs to inform routing and scaling decisions} (Sections~\ref{subsec:architecture} and~\ref{subsec:scaling_policy}).
    \item \rev{\texttt{on-backend-event} is invoked whenever a serving instance reports an event over a supported transport (e.g., HTTP or ZeroMQ), such as cache insertions and evictions. }
\end{itemize}

This design follows the principle of \emph{serverless for serverless}, where the scheduling logic itself is an ephemeral function, consistent with the FaaS service model, except that invocation is co-located with the control plane.

\paragraph{State and Fault Isolation}
Affinity functions execute in a deny-by-default sandbox with no network access; every capability must be explicitly granted in the deployment configuration.
The only stateful capability exposed to affinity functions is a host-managed key-value map for each serving instance. Affinity functions update these maps from backend events and consult them during request scoring.
Since the maps are maintained by the host and shared across affinity function invocations, they provide a consistent view of the state of all serving instances, enabling routing policies whose decisions depend on one or multiple instances.
If an affinity function exceeds its resource limits or traps, it is transparently replaced and re-initialized while the host-managed state is preserved, isolating faults in user code from the control plane.
Affinity-function execution time is measured per invocation, and the memory footprint of the host-managed state can likewise be accounted for, making both terms of the billing model measurable.

\subsection{Scaling and Lifecycle Management}
\label{subsec:scaling_policy}
\revlabel{R2.M6}%
\rev{Instance provisioning and lifecycle management remain the responsibility of the underlying FaaS control plane, whose scaling policy determines when to spawn new instances or terminate idle ones.}
\rev{Supporting such policies within the proposed model requires adapting how instances are terminated. First, instances may hold in-flight requests for extended periods. This makes standard idle-timeout approaches used in traditional FaaS platforms insufficient. Second, cache-aware routing may keep instances alive but underutilized by assigning them only a few requests. To account for both cases, we adopt a \emph{graceful draining} strategy: when scaling down, an instance is marked as \textit{near-termination}, and no new requests are assigned to it. The instance drains its queue until completion, after which it is terminated by the control plane.}
\rev{Affinity functions can expose workload-specific information to the control plane (e.g., request costs) to inform scaling decisions} (Section~\ref{subsubsec:scaling}).
\revlabel{R2.Q3}%
\rev{Regarding failure handling, the current prototype does not automatically recover in-flight requests after instance failures or invocation timeouts.}

\subsection{Implementation}
\label{subsec:framework_implementation}
\toolname{} is written in Rust, using \texttt{actix-web} for the web server, \texttt{tokio} for asynchronous execution, and \texttt{serde} for serialization and deserialization. 
User-defined affinity functions are executed as WebAssembly components through \texttt{wasmtime}. A configurable pool of affinity-function instances serves concurrent scoring and event calls, all sharing the host-managed key-value maps. Execution timeouts are enforced through epoch-based interruption.
Each affinity-function instance owns a private linear memory, whose growth can be capped by the host runtime, and has no direct access to host memory.
Affinity-function selection, pool size, timeout, environment variables (\texttt{wasi\_env}), and read-only preopened directories (\texttt{wasi\_dirs}) are all declared in \toolname{}'s configuration file, so routing policies can be swapped, parameterized, and confined without recompiling \toolname{}.

\section{Specializing \toolname{} for LLM Serving}
\label{sec:scheduling-llms}

\revlabel{R4.1}
\rev{We now describe a practical application of }\toolname{}.
\rev{We choose LLM inference as our target workload, one of the most resource-intensive and widely deployed cloud workloads, as it exposes the limitations of traditional FaaS scheduling, particularly regarding continuous batching and KV-cache reuse, as discussed in} Section~\ref{sec:background}.
\rev{Our implementation builds on \textit{vLLM}}~\cite{10.1145/3600006.3613165}\rev{, a popular open-source LLM inference engine that supports both continuous batching and the emission of KV-cache block events.}

\subsection{KV-Cache-Aware Routing}
\label{subsec:cache-affinity}
We specialize \toolname{} for LLM workloads through a WebAssembly affinity function implementing KV-cache-aware routing~\cite{10.5555/3768039.3768067,10.1145/3600006.3613165,ye-etal-2024-chunkattention}.
It enables routing requests sharing a common prefix to the same instance, maximizing cache reuse and reducing redundant prefill computation.
Serving instances publish KV-cache events emitted by vLLM~\cite{vllm_cache_events} via ZeroMQ; the host delivers each event to the function's \texttt{on-backend-event} entry point.
Each update carries a block identifier computed by vLLM as a chained hash over the token sequence, where the hash of block $k$ depends on the content of block $k$ and the hash of the preceding block:
\begin{align}
	h_0 & = \texttt{hash}(\emptyset,\ \text{tokens}[0:B]) \nonumber           \\
	h_k & = \texttt{hash}(h_{k-1},\ \text{tokens}[k \cdot B : (k+1) \cdot B])
	\label{eq:hash_chain}
\end{align}

\noindent where $B$ is the block size in tokens.
For each event, the affinity function updates the corresponding per-instance \textit{KV-cache Index}, using block hashes as keys to track the set of blocks currently resident on that instance.
This shared state provides the affinity function with a near-real-time, fine-grained view of KV-cache placement across serving instances, significantly reducing cache misses compared to heuristic-based approaches relying on stale or approximate state.

\paragraph{Cache Affinity Score}
For each incoming request, the Global Scheduler invokes the affinity function, which tokenizes the input and computes the corresponding hash chain: each hash uniquely identifies a KV-cache block that may reside in one or more serving instances.
The hash chain is computed once and matched against the per-instance cache state, requiring $O(N \cdot L)$ lookups for a chain of length $L$ over $N$ active instances.

For each instance, the affinity function evaluates how much of the prefix is already cached by scanning the chain in order and counting consecutive matches from the beginning.
The process stops at the first miss, enforcing that only contiguous blocks contribute to the score; this reflects LLM inference semantics, where cache reuse is only beneficial if the prefix can be reconstructed without gaps.
This yields a per-instance score, which the affinity function returns to the Global Scheduler.

\paragraph{Load Balancing and Routing}
The affinity function combines cache affinity with the current load of each candidate instance. In addition, it estimates the cost of the request as the number of input tokens plus the maximum number of output tokens requested. This cost is used by the scheduler to update the load of the selected instance.
Given the score computed by the affinity function, the Global Scheduler selects the instance that maximizes it:
\begin{equation}
	\hat{\imath} = \argmax_{i} \left( \sigma(r, i) \cdot B - \lambda \cdot \ell(i) \right)
	\label{eq:routing_score}
\end{equation}

\noindent where $\sigma(r,i)$ is the number of consecutive prefix blocks of request $r$ on instance $i$, $B$ is the KV-cache block size in tokens, and $\ell(i)$ is the cumulative estimated request cost currently assigned to instance $i$, i.e., its active cost (Section~\ref{subsec:architecture}).
\revlabel{R2.M3}
\rev{The parameter $\lambda \geq 0$ controls the trade-off between cache affinity and load balancing: at $\lambda = 0$, the score depends only on cache affinity; as $\lambda$ increases, load becomes dominant.}
This is a simple linear heuristic; we select $\lambda$ empirically based on the workload (Section~\ref{sec:eval-score}).

\subsection{Implementation}
The serving function uses the inference server presented in Section~\ref{subsec:setup}.
The affinity function is written in Rust, compiled to a WASI~Preview~2 WebAssembly component, and uses \texttt{tokenizers}~0.23.1. Tokenizer assets are exposed as read-only files, while the block size and hash seed are supplied through environment variables and must match vLLM's configuration.

\section{Evaluation on LLM Serving}
\label{sec:eval}
We evaluate how \toolname{} can address the limitations of LLM inference serving in serverless environments (Section~\ref{sec:background}).

\subsection{Experimental Setup}
We deployed \textit{openai/gpt-oss-20b} across two workloads, using the setup detailed in Section~\ref{subsec:setup}.
For the multi-turn conversational workload (ChatAlpaca), we deployed 4~vLLM instances with 1 GPU each. 
\revlabel{R2.M3}
\rev{For the evaluation of the load penalty parameter $\lambda$, we replayed the dataset turn-by-turn at a constant $235~\text{req/s}$.} For comparison against vLLM Router, scaling analysis and evaluation of runtime overhead, we mirrored the setup in Section~\ref{subsec:kv-cache} and replayed the dataset mapped to the trace in Figure~\ref{fig:kv-cache-trace}. We set the affinity-function pool size to 8.
For the agentic workload, we used the \textit{Tool\&Agent} dataset from \textit{Mooncake}~\cite{305212} at $50~\text{req/s}$.
Due to the long input sequences of the trace (Table~\ref{tab:toolagent_stats}), we deployed 4 vLLM instances, each allocated 4~GPUs to meet the increased memory requirements. Requests with an output length $\leq 1$ were excluded.  We set the affinity-function pool size to 32.
All experiments, excluding CPU profiling (1 run) and lambda tuning (5 runs), were repeated ten times. Unless stated otherwise (e.g., in the ablation study), \toolname{} was configured with hybrid push\&pull and precise routing enabled, a push/pull batch size of 256/32, and a batch timeout of 10~ms. Precise routing is provided by the affinity function described in Section~\ref{subsec:cache-affinity}.

\begin{table}[t]
    \centering
    \footnotesize
    \caption{Input/output token length for the Tool\&Agent dataset.}
    \begin{tabular}{lrrrr}
        \toprule
        \textbf{Token Type} & \textbf{Min} & \textbf{Max} & \textbf{Mean} & \textbf{Median} \\
        \midrule
        Input (tokens)  & 891 & 126{,}195 & 8{,}552 & 6{,}342 \\
        Output (tokens) & 2   & 2{,}000   & 183     & 31      \\
        \bottomrule
        \multicolumn{5}{l}{\footnotesize Total requests: 23{,}498} \\
    \end{tabular}
    \label{tab:toolagent_stats}
\end{table}

\subsection{Ablation Study}
\revlabel{R2.M3}%
\rev{We conduct a $2 \times 2$ ablation of our scheduling components} (Section~\ref{sec:scheduling-llms}) \rev{under the \textit{Tool\&Agent} workload, comparing push-only and hybrid push\&pull scheduling with least-loaded or precise KV-cache-aware routing} (Table~\ref{tab:ablation}).

\begin{figure}[t]
    \centering
    \includegraphics[width=0.95\linewidth]{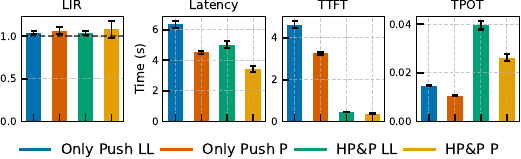}
    \caption{Comparison of average LIR (in terms of requests), latency, TTFT, and TPOT across ablation configurations.}
    \label{fig:ablation_metrics}
\end{figure}

\rev{The \textit{Only Push Least Loaded} configuration acts as a serverless static batching baseline. It achieves a low TPOT ($14.75~\text{ms}$) as the GPU is fully dedicated to decoding after prefill, reducing resource contention. However, it suffers from severe queuing delays, resulting in a high TTFT ($4626.72~\text{ms}$) and latency ($6.35~\text{s}$). Enabling precise KV-cache-aware routing ($\lambda = 0.01$, selected in} Section~\ref{sec:eval-score}) \rev{also benefits static batching (\textit{Only Push Precise}), reducing TTFT by $29.26\%$, latency by $28.82\%$, and TPOT by $27.73\%$.}
\rev{Introducing the pull mechanism while retaining least-loaded routing (\textit{HybridPush\&Pull Least Loaded}) reduces TTFT by $90.11\%$, but increases TPOT by $167.86\%$ due to resource contention between prefill and decode.}
\rev{Adding precise KV-cache-aware routing (\textit{HybridPush\&Pull Precise}) further reduces TTFT, latency, and TPOT by $17.08\%$, $31.67\%$, and $33.46\%$, respectively, relative to its least-loaded counterpart. Compared to \textit{Only Push Precise}, enabling the pull mechanism reduces TTFT by $88.41\%$.}
\rev{Since the LIR (in terms of requests) remains comparable across configurations ($1.04$--$1.08$ in} Figure~\ref{fig:ablation_metrics}), \rev{the performance gains from precise routing suggest improved cache reuse rather than better load distribution.}

\begin{figure}[t]
    \centering
    \includegraphics[width=0.90\linewidth]{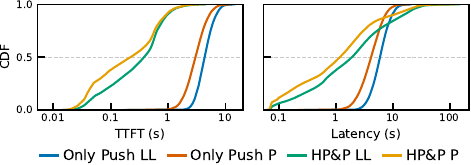}
    \caption{Per-request TTFT and latency ECDFs across ablation configurations.}
    \label{fig:ablation_ecdf}
\end{figure}

\revlabel{R2.M5}%
\rev{Finally, \textit{HybridPush\&Pull} configurations exhibit a longer latency tail compared to \textit{Only Push}} (Figure~\ref{fig:ablation_ecdf}), \rev{with p99 values of $30.8/36.3~\text{s}$ versus $11.0/13.6~\text{s}$, respectively, for \textit{Precise}/\textit{Least Loaded} routing. This is consistent with the effects of chunked prefill and preemption mechanisms in vLLM} (Section~\ref{subsec:cbvssb}), \rev{trading tail latency for improved median latency. Together, these results demonstrate that hybrid push\&pull scheduling and cache-affinity routing individually reduce mean TTFT and latency, with their combination achieving the lowest values for both metrics.}

\begin{table}[t]
    \centering
    \footnotesize
    \setlength{\tabcolsep}{2.3pt}
    \caption{Ablation study under Tool\&Agent. $M \pm SD$ across runs.}
    \begin{tabular}{@{}llccc@{}}
        \toprule
        \textbf{Scheduling} & \textbf{Routing} & \textbf{TTFT (ms)} & \textbf{TPOT (ms)} & \textbf{Latency (s)} \\
        \midrule
        Only Push & Least Loaded & $4626.72 \pm 174.52$ & $14.75 \pm 0.32$ & $6.35 \pm 0.21$ \\
        \rev{Only Push} & \rev{Precise} & $3273.04 \pm 66.37$ & $10.66 \pm 0.22$ & $4.52 \pm 0.09$ \\
        HP\&P & Least Loaded & $457.50 \pm 11.38$ & $39.51 \pm 1.71$ & $5.02 \pm 0.22$ \\
        HP\&P & Precise & $379.34 \pm 15.43$ & $26.29 \pm 1.52$ & $3.43 \pm 0.19$ \\
        \bottomrule
    \end{tabular}
    \label{tab:ablation}
\end{table}
 
\subsection{Cache Affinity Score}
\label{sec:eval-score}
\begin{figure}[t]
	\centering
	\includegraphics[width=0.89\linewidth]{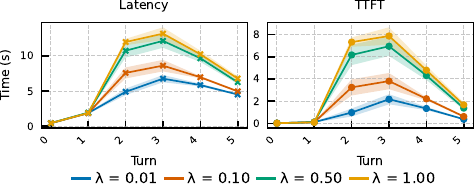}
	\caption{Per-turn comparison of TTFT and latency across $\lambda$ configurations.}
	\label{fig:lambda}
\end{figure}

\revlabel{R2.M3}%
\rev{We explore the trade-off between cache affinity and load balancing by replaying the ChatAlpaca dataset turn-by-turn at a constant $235~\text{req/s}$, varying the load penalty parameter} (Section~\ref{subsec:cache-affinity}) \rev{$\lambda \in \{0.01, 0.1, 0.5, 1\}$.}
\rev{Considering the aggregated results across all turns} (Table~\ref{tab:lambda}), \rev{performance degrades monotonically as $\lambda$ increases, with $\lambda = 0.01$ achieving the best overall results. In contrast, at $\lambda = 1$, TTFT increases by $357.7\%$ and throughput decreases by $7.08\%$ compared to $\lambda = 0.01$.}
\rev{This trend is consistent across turns} (Figure~\ref{fig:lambda}). In turns~0--1, where short prefixes limit cache reuse, performance is nearly identical across $\lambda$ values as routing favors load balancing. Yet, for turns~2--5, longer cached prefixes favor stronger cache affinity, making lower $\lambda$ preferable.
Consequently, we fix $\lambda = 0.01$ for all subsequent evaluations.
 
\begin{table}[t]
    \centering
    \footnotesize
    \setlength{\tabcolsep}{2.3pt}
    \caption{Performance under different load penalty values $\lambda$.
    $M \pm SD$ across runs.}
    \begin{tabular}{lcccc}
        \toprule
        $\lambda$ & \textbf{TTFT (s)} & \textbf{Lat. (s)} & \textbf{Req/s} & \textbf{Tok/s} \\
        \midrule
        0.01 & $0.78 \pm 0.08$ & $3.56 \pm 0.10$ & $213.71 \pm 1.33$ & $94{,}544 \pm 587$ \\
        0.10 & $1.66 \pm 0.24$ & $4.61 \pm 0.26$ & $209.22 \pm 1.99$ & $92{,}555 \pm 880$ \\
        0.50 & $3.09 \pm 0.31$ & $6.27 \pm 0.35$ & $201.07 \pm 2.65$ & $88{,}951 \pm 1{,}174$ \\
        1.00 & $3.57 \pm 0.25$ & $6.79 \pm 0.28$ & $198.57 \pm 1.86$ & $87{,}845 \pm 824$ \\
        \bottomrule
    \end{tabular}
    \label{tab:lambda}
\end{table}

\subsection{Runtime Overhead}
\label{subsec:overhead_llm}
We now analyze the runtime overhead of the affinity function introduced in Section~\ref{sec:scheduling-llms} under ChatAlpaca and Tool\&Agent.

\paragraph{CPU Overhead}
\revlabel{R1.2}%
\rev{We profile the two entry points exposed by the affinity-function interface: \texttt{score-instances} (SI), invoked once per incoming request to compute affinity scores, and \texttt{on-backend-event} (OBE), invoked upon receiving an instance update.} Table~\ref{tab:overhead-percentiles} \rev{reports their per-call latency distributions under ChatAlpaca, measured over $86{,}493$ scoring calls and $93{,}050$ backend-event calls.}
SI has a median latency roughly an order of magnitude higher than OBE.
A flamegraph over the lifetime of a single affinity-function instance attributes $86\%$ of cumulative time to SI and $11\%$ to OBE. A further  $2.28\%$ is spent in \texttt{cabi\_realloc}, used to allocate buffers across the host-guest boundary.
\rev{Within SI, $86.20\%$ of the time is spent tokenizing the request prompt, indicating that most of the scoring cost is attributable to the workload-specific affinity logic rather than the affinity-function abstraction itself.}
Only SI lies on the request critical path, with its median and p95 costs corresponding to $0.48\%$ and $1.67\%$ of the mean TTFT achieved by \toolname{} on this workload ($186.73$~ms, Table~\ref{tab:comparison_vllm_chatalpaca}), respectively.
\rev{Acquiring an affinity-function instance takes $0.54$/$2.02~\mu$s at p50/p95, while queries/stores to the host-managed key-value maps take $0.064$/$0.576~\mu$s at p50, respectively.
Under higher concurrency, scoring requests may wait for an available affinity-function instance, while concurrent map accesses may introduce contention.
A larger affinity-function pool could reduce waiting time, at the cost of higher memory consumption, as discussed below.}

\begin{table}[t]
    \centering
    \footnotesize
    \setlength{\tabcolsep}{1.0pt}
    \caption{Per-call latency of affinity-function entry points.}
    \begin{tabular}{lcccccc}
        \toprule
        \textbf{Function} & \textbf{Mean} & \textbf{p50} & \textbf{p90} & \textbf{p95} & \textbf{p99} & \textbf{p100} \\
        \midrule
        SI  & $1.23$~ms    & $899.07~\mu$s & $2.58$~ms     & $3.12$~ms     & $4.20$~ms     & $10.66$~ms \\
        OBE & $91.41~\mu$s & $66.75~\mu$s  & $182.40~\mu$s & $245.76~\mu$s & $445.18~\mu$s & $4.43$~ms \\
        \bottomrule
    \end{tabular}
    \label{tab:overhead-percentiles}
\end{table}

\paragraph{Memory Overhead}
Table~\ref{tab:overhead-memory} reports \toolname{}'s memory footprint under both ChatAlpaca and Tool\&Agent, with the host heap sampled every $200$~ms over the lifetime of the process.
The shared KV-cache index, accessed through the host-managed state interface, occupies $6.23$ and $28.98$~MiB, respectively, holding approximately $726$K and $3.38$M live entries. Each entry stores an $8$-byte hash and a $1$-byte presence marker, for $9$~bytes per tracked block.
Host heap usage, which includes in-flight requests, scheduling state, and network connections, averages $866$~MiB with a pool of $8$ affinity-function instances and $1000$~MiB with $32$, \rev{a $15.47\%$ increase.}
In both configurations, heap usage peaks transiently during the initial workload phase, remaining below $1.7$~GiB.
Peak resident memory instead grows from $1742$ to $7132$~MiB across the two configurations, driven by the guest memory of the affinity-function instances. Each instance reserves $201$~MiB of virtual memory space, reported as multiples of Wasmtime's default page size ($64$~KiB), and loads its own copy of the tokenizer data at startup.
Guest memory, rather than host-side scheduler state, scales with the pool size. Sharing tokenizer data across instances could reduce replication, at the cost of coupling otherwise independent affinity-function instances.

\begin{table}[t]
    \centering
    \footnotesize
    \setlength{\tabcolsep}{2.0pt}
    \caption{\toolname{}'s memory footprint. $M \pm SD$ across runs.}
    \begin{tabular}{lcc}
        \toprule
        \textbf{Metric} & \textbf{ChatAlpaca} & \textbf{Tool\&Agent} \\
        \midrule
        Affinity-function instances            & $8$ & $32$ \\
        KV-cache index (MiB)          & $6.23 \pm 0.00$ & $28.98 \pm 0.00$ \\
        Host heap, avg (MiB)        & $866 \pm 30$ & $1000 \pm 25$ \\
        Host heap, peak (MiB)       & $1403 \pm 9$ & $1675 \pm 26$ \\
        Peak RSS (MiB)     & $1742 \pm 142$ & $7132 \pm 254$ \\
        \bottomrule
    \end{tabular}
    \label{tab:overhead-memory}
\end{table}

\subsection{Comparison Against vLLM Router}
\revlabel{R2.M1}%
\rev{We compare} \toolname{} \rev{against four vLLM Router policies: \textit{Round Robin (RR)}, distributing requests evenly across instances; \textit{Cache Aware (CA)},  heuristically estimating prefix cache locality; \textit{Session Aware (SA)}, also known as \textit{Consistent Hashing}, directing requests from the same session/user to the same instance; and \textit{KV Aware (KVA)}, tracking precise KV-cache state through vLLM events.}
\rev{Unlike the linear score used by} \toolname{} (Section~\ref{subsec:cache-affinity})\rev{, KVA combines cache affinity and load through a multiplicative cost function.}
\revlabel{R2.Q4}
\rev{RR, SA, and KVA use their default parameters. For CA, we set the cache threshold to $0.5$ after tuning on both workloads.}\footnote{\rev{We use vLLM Router v0.1.12 for RR, CA, and SA, and v0.1.17 for KVA, which was introduced later during the revision of this manuscript.}}
\rev{To assess statistical significance, we apply two-sided Welch's $t$-tests to per-run metrics with Holm correction. We estimate $95\%$ CIs using run-level bootstrap.}

\subsubsection{Multi-turn Conversational Workload}
\label{subsec:mtc-w}
\begin{figure}[t]
	\centering
	\includegraphics[width=0.95\linewidth]{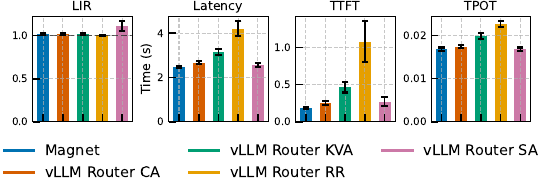}
	\caption{Comparison of LIR (in terms of total tokens), latency, TTFT, and TPOT across routing policies under the ChatAlpaca workload.}
	\label{fig:comparison_vllm_chatalpaca}
\end{figure}

\revlabel{R2.Q4}%
\rev{Under ChatAlpaca} (Table~\ref{tab:comparison_vllm_chatalpaca}), \toolname{} \rev{achieves the lowest TTFT ($186.73~\text{ms}$) and latency, with nearly perfect load balance in terms of total tokens (LIR $\approx 1.02$ in} Figure~\ref{fig:comparison_vllm_chatalpaca}).
\rev{Cache Aware  maintains comparable throughput but incurs a $36.15\%$ higher TTFT, corresponding to a $26.55\%$ TTFT reduction achieved by} \toolname{} \rev{($p=1.68\times10^{-4}$, $95\%$ CI: $20.23\%$--$31.79\%$).
By relying on an approximate heuristic, CA achieves a high KV-cache hit rate, suggesting that it captures cache locality reasonably well under this workload, although its hit rate is $4.73\%$ lower than that of} \toolname{}. \rev{Its load distribution is less balanced in terms of requests, with an average LIR of $1.282$.
Session Aware deterministically maps sessions to instances, exhibiting TTFT and latency increases of $44.23\%$ and $4.07\%$ compared to} \toolname{}, \rev{respectively. In a multi-turn conversation, routing each turn to a fixed instance is a strong heuristic for cache reuse. Indeed, SA achieves a KV-cache hit rate of $60.17\%$. Yet, it does not account for load balancing, exhibiting a higher LIR in terms of total tokens.
When an instance evicts KV-cache blocks for a given conversation, SA continues forwarding follow-up requests to the same instance regardless.}
\revlabel{R2.M1}
\rev{Despite tracking precise KV-cache state, KV Aware incurs a $148.29\%$ higher TTFT and achieves an $18.61\%$ lower KV-cache hit rate than} \toolname{}.
Round Robin is characterized by the lowest KV-cache hit rate and the highest TTFT and latency, consistent with its lack of cache awareness.
\revlabel{R2.M4}%
\rev{Finally, average GPU utilization is comparable across all policies ($73.07$--$76.56\%$), with} \toolname{} \rev{achieving $76.52\%$.}

\begin{table}[t]
    \centering
    \footnotesize
    \setlength{\tabcolsep}{1.2pt}
    \caption{Performance comparison against vLLM Router policies
    under the ChatAlpaca workload. $M \pm SD$ across runs.}
    \begin{tabular}{lccccc}
        \toprule
        \textbf{Conf.} &
        \textbf{TTFT (ms)} &
        \textbf{Lat. (s)} &
        \textbf{Req/s} &
        \textbf{LIR (req)} &
        \rev{\textbf{Hit (\%)}} \\
        \midrule
        M   & $186.73 \pm 11.39$  & $2.46 \pm 0.06$
            & $235.16 \pm 0.22$ & $1.018 \pm 0.010$
            & $59.15 \pm 0.04$ \\
        CA  & $254.23 \pm 29.94$  & $2.66 \pm 0.07$
            & $235.03 \pm 0.36$ & $1.282 \pm 0.026$
            & $56.35 \pm 0.14$ \\
        SA  & $269.32 \pm 60.53$ & $2.56 \pm 0.10$
            & $233.60 \pm 1.15$ & $1.110 \pm 0.056$
            & $60.17 \pm 0.00$ \\
        \rev{KVA} & $463.64 \pm 69.29$ & $3.15 \pm 0.15$
            & $233.13 \pm 0.68$ & $1.025 \pm 0.013$
            & $48.14 \pm 0.16$ \\
        RR  & $1079.57 \pm 275.75$ & $4.19 \pm 0.34$
            & $230.13 \pm 2.90$ & $1.000 \pm 0.000$
            & $34.67 \pm 0.07$ \\
        \bottomrule
    \end{tabular}
    \label{tab:comparison_vllm_chatalpaca}
\end{table}
 
\subsubsection{Tool\&Agent Workload}
\label{subsubsec:toolandagent}
For this workload we omit SA, as requests share prefixes across users rather than within a session, limiting the benefits of session-based routing.
\revlabel{R2.Q4}
\rev{All configurations sustain approximately $50~\text{req/s}$ with comparable mean GPU utilization ($64.83\%$--$67.21\%$).} As shown in Table~\ref{tab:comparison_vllm_toolagent}, \toolname{} \rev{achieves the lowest TTFT ($377.83~\text{ms}$). While Cache Aware provides the lowest TPOT, $10.23\%$ lower than} \toolname{}, \rev{it incurs a $29.19\%$ higher TTFT. The latency difference between CA and} \toolname{} \rev{is not statistically significant.} 
\revlabel{R2.M1}%
\rev{KV Aware incurs increases of $27.64\%$/$28.41\%$/$27.25\%$ in TTFT/latency/TPOT, respectively, over} \toolname{}. \rev{Compared to KVA,} \toolname{} \rev{achieves a TTFT reduction of $21.65\%$ ($p = 5.01 \times 10^{-8}$, $95\%$ CI: $19.24\%$--$24.04\%$).}
\rev{Round Robin, lacking a workload-aware mechanism, performs worst across all latency metrics, with increases of $19.43\%$/$59.63\%$/$66.46\%$ in TTFT/latency/TPOT, respectively, over CA.}
\rev{The Tool\&Agent dataset exhibits significant KV-cache reuse across requests that share common tool definitions and system prompts.}
\revlabel{R2.M4}
\toolname{} \rev{achieves the highest KV-cache hit rate, improving over CA, KVA, and RR by $2.85\%$, $12.14\%$, and $33.09\%$, respectively, while maintaining an LIR close to that of RR.}
\rev{By prioritizing cache reuse, it incurs a minor TPOT penalty compared to CA, likely due to prefill-decode contention. In contrast, KVA achieves lower cache reuse despite tracking precise KV-cache state,  as its cost function may favor less-loaded instances over those with longer cached prefixes.}

\begin{table}[t]
    \centering
    \footnotesize
    \setlength{\tabcolsep}{1.8pt}
    \caption{Performance comparison against vLLM Router policies
    under the Tool\&Agent workload. $M \pm SD$ across runs.}
    \begin{tabular}{lccccc}
        \toprule
        \textbf{Conf.} &
        \textbf{TTFT (ms)} &
        \textbf{Lat. (s)} &
        \textbf{TPOT (ms)} &
        \textbf{LIR (req)} &
        \rev{\textbf{Hit (\%)}} \\
        \midrule
        M   & $377.83 \pm 9.21$  & $3.45 \pm 0.15$
            & $26.50 \pm 1.08$  & $1.056 \pm 0.017$
            & $62.06 \pm 0.02$ \\
        CA  & $488.13 \pm 19.24$ & $3.27 \pm 0.24$
            & $23.79 \pm 1.73$  & $1.764 \pm 0.033$
            & $60.34 \pm 0.09$ \\
        \rev{KVA} & $482.26 \pm 22.14$ & $4.43 \pm 0.21$
            & $33.72 \pm 1.43$  & $1.081 \pm 0.038$
            & $55.34 \pm 0.15$ \\
        RR  & $582.98 \pm 10.08$ & $5.22 \pm 0.18$
            & $39.60 \pm 1.27$  & $1.000 \pm 0.000$
            & $46.63 \pm 0.11$ \\
        \bottomrule
    \end{tabular}
    \label{tab:comparison_vllm_toolagent}
\end{table}

\subsubsection{SLO Attainment}
\begin{figure}[t]
    \centering
    \includegraphics[width=0.90\linewidth]{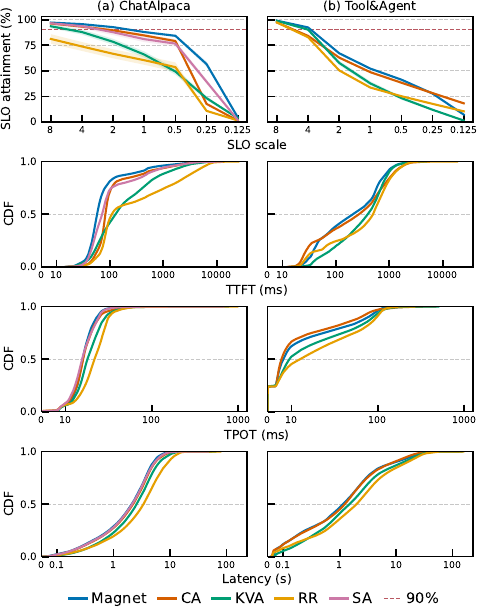}
    \caption{\rev{SLO attainment (mean $\pm$ SD across runs) and pooled per-request TTFT, TPOT, and latency ECDFs under ChatAlpaca (a) and Tool\&Agent (b).}}
    \label{fig:slo_attainment}
\end{figure}

\revlabel{R2.M5}%
\rev{We compare the \textit{Service Level Objective (SLO)} attainment of} \toolname{} \rev{and the evaluated vLLM Router policies. A request satisfies the SLO if both its TTFT and TPOT fall within their respective thresholds.}
\rev{Following} DistServe~\cite{10.5555/3691938.3691949}, \rev{we adopt reference TTFT and TPOT thresholds of $250$ and $100~\text{ms}$, respectively, and jointly scale them by a factor $\alpha$} (Figure~\ref{fig:slo_attainment}).

\rev{In ChatAlpaca,} \toolname{} \rev{achieves the highest mean SLO attainment across all evaluated scaling factors.}
\rev{At $\alpha=1$,} \toolname{} \rev{attains $87.91\%$, compared to $84.58\%$ for CA, and at $\alpha=2$, it is the only configuration that exceeds the $90\%$ attainment target ($92.70\%$).}
\rev{At $\alpha=0.25$,} \toolname{} \rev{attains $56.56\%$, compared to $39.31\%$ for SA, $23.24\%$ for KVA, $17.59\%$ for CA, and $10.78\%$ for RR. Interestingly, SA achieves more than twice the attainment of CA at this scale, consistently with its lower p25 TTFT ($50.58~\text{ms}$) than CA ($69.42~\text{ms}$). Yet, SA exhibits a higher p99 ($3.69~\text{s}$) than CA ($3.31~\text{s}$), consistent with its higher mean TTFT.}

\rev{Under Tool\&Agent, the same SLO thresholds are harder to satisfy, due to the higher prefill costs associated with this workload.}
\rev{At $\alpha=1$ ($52.12\%$),} \toolname{} \rev{achieves the highest attainment, followed by CA ($48.63\%$), KVA ($37.66\%$), and RR ($33.56\%$).}
\rev{Despite KVA achieving a lower mean TTFT than CA, the latter exhibits a lower median TTFT ($271.20$ vs. $395.27~\text{ms}$) and TPOT ($5.80$ vs. $9.11~\text{ms}$), consistent with its higher attainment at this scale.}
\rev{This trend reverses with more relaxed thresholds. At $\alpha=4$, both} \toolname{} \rev{and KVA exceed the $90\%$ target, achieving $92.43\%$ and $90.24\%$, respectively, while CA and RR attain $84.13\%$ and $82.82\%$.}
\rev{Under stricter SLOs, CA surpasses} \toolname{} \rev{in terms of attainment at the cost of higher tail latency. At $\alpha=0.25$, CA marginally outperforms}
\toolname{} (\rev{$28.15\%$ vs. $27.68\%$). At $\alpha=0.125$, corresponding to $31.25~\text{ms}$ TTFT and $12.50~\text{ms}$ TPOT, CA achieves $18.17\%$, resulting in $2.56\times$ the attainment of} \toolname{}. \rev{This is reflected by CA achieving a lower p10 TTFT ($24.40~\text{ms}$) than} \toolname{} \rev{($34.11~\text{ms}$). Yet, CA exhibits a p90 TTFT of $1{,}255~\text{ms}$ and the highest p99 ($2{,}572~\text{ms}$) across all the evaluated vLLM Router policies, $38.52\%$ and $30.56\%$ higher than those of} \toolname{} \rev{($906$ and $1{,}970~\text{ms}$), respectively.}

\begin{insightbox}
\toolname{} matches specialized LLM serving systems while retaining a workload-agnostic serverless architecture. This demonstrates that high-performance LLM serving can be enabled through general-purpose scheduling primitives rather than a workload-specific scheduler.
\end{insightbox}

\subsection{Scaling Scenario}
\label{subsubsec:scaling}
\revlabel{R1.3}%
\rev{We investigate whether} \toolname{} \rev{can retain its performance and cache locality under dynamic scaling, using the workload from} Section~\ref{subsec:mtc-w}.
\rev{We compare \textit{Serverful}, with four fixed instances, against five configurations scaling from one to four instances. All instances are pre-allocated.} 
\rev{The evaluated scaling policy relies on the active cost maintained by} \toolname{}, \rev{whose semantics are defined by the affinity function} (Section~\ref{subsec:cache_affinity_scheduling}).
\rev{An instance is activated when all active instances reach a configurable cost threshold. When the average drops below a second threshold, an instance is deactivated and gracefully drained.}
\rev{For LLM inference, this cost is expressed in tokens} (Section~\ref{subsec:cache-affinity}).
\rev{We vary the scale-up threshold ($100$k, $200$k, and $400$k tokens), keeping the scale-down threshold fixed at $40$k (\textit{U100}, \textit{U200}, and \textit{U400}). Similarly, we evaluate scale-down thresholds of $20$k and $80$k (\textit{D20} and \textit{D80}), keeping the scale-up threshold at $200$k.}

\begin{figure}[t]
    \centering
    \includegraphics[width=0.95\linewidth]{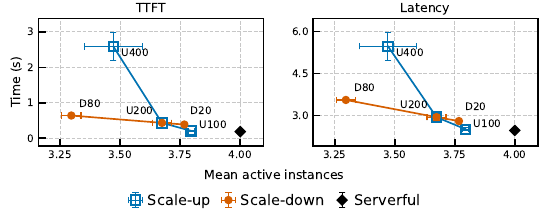}
    \caption{\rev{Mean TTFT and latency vs time-averaged number of active instances across scaling thresholds under ChatAlpaca. Error bars indicate SD across runs.}}
    \label{fig:scaling_sensitivity}
\end{figure}

\begin{figure}[t]
    \centering
    \includegraphics[width=0.95\linewidth]{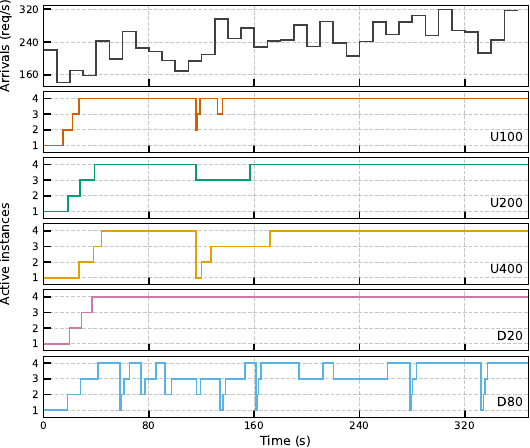}
    \caption{\rev{Arrival rate and number of active instances across scaling thresholds.}}
    \label{fig:scaling_timeline}
\end{figure}

\begin{figure}[t]
    \centering
    \includegraphics[width=0.85\linewidth]{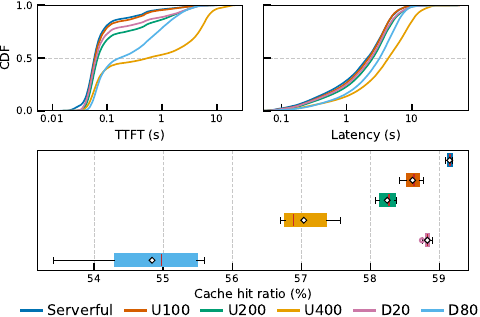}
    \caption{\rev{TTFT and latency ECDFs and per-run KV-cache hit rates across scaling configurations under ChatAlpaca.}}
    \label{fig:scaling_ecdf}
\end{figure}

\rev{All configurations maintain similar throughput ($235.04$--$235.16~\text{req/s}$). Yet, their performance heavily depends on the scaling thresholds} (Figure~\ref{fig:scaling_sensitivity}).
\rev{\textit{U100} incurs only a $1.66\%$ latency and $11.78\%$ TTFT increase over \textit{Serverful} while maintaining $5.13\%$ fewer active instances on average.}
\rev{It also maintains p99 TTFT and latency close to \textit{Serverful} ($3.29$ vs. $3.26~\text{s}$ and $8.49$ vs. $8.60~\text{s}$, respectively), showing that a reactive scaling threshold does not substantially degrade tail performance.}
\rev{Indeed, performance depends not only on the number of active instances but also on how quickly they are activated.}
\rev{\textit{U400} exhibits a TTFT $4.04\times$ that of \textit{D80}, despite maintaining more active instances on average ($3.472$ vs. $3.296$).} 
\rev{As shown in} Figure~\ref{fig:scaling_timeline}, \rev{\textit{U400} reacts slowly to changes in the arrival rate, both during initial scale-up and after scaling down.}
\rev{Similarly, \textit{D20} exhibits an $85.14\%$ higher TTFT than \textit{U100}, despite a comparable number of active instances, suggesting that a conservative scale-down policy does not necessarily compensate for delayed activation.}
\rev{Scaling also affects the ability of} \toolname{} \rev{to leverage cached state} (Figure~\ref{fig:scaling_ecdf}).
\rev{Although the cached state is retained upon deactivation, it cannot be exploited until instance reactivation.}
\rev{As such, \textit{U100} maintains a median cache-hit rate close to \textit{Serverful} ($58.63\%$ vs. $59.15\%$). Increasing the scale-down threshold from $40$k to $80$k results in more frequent deactivation ($1.9$ vs. $20$ per run) and lower cache-hit rates ($58.26\%$ vs. $54.97\%$).}

\toolname{} \rev{can retain its benefits under dynamic scaling, preserving hybrid push\&pull scheduling and leveraging affinity functions to inform scaling decisions. Yet, aggressive scale-down may limit the effectiveness of affinity routing and cache reuse. This motivates reactive scale-up, complemented by startup optimizations} (Section~\ref{sec:related_work}), \rev{and locality-aware scale-down policies.}

\section{Evaluation on Other Serverless Services}
\label{sec:other_workloads}
To demonstrate the generality of \toolname{}, we further evaluate it on two stateful serverless services.

\subsection{Social Network}
\label{subsec:social}
We evaluate \toolname{}'s cache-affinity routing with the DeathStarBench Social Network microservice~\cite{10.1145/3297858.3304013}.

\subsubsection{Experimental Setup}
We conducted our experiments on a machine with two 64-core AMD EPYC 9534 @ 2.45GHz CPUs and $1.5$~TB of RAM, hosting \toolname{}, the serving function instances, and the application microservices.
\toolname{} was configured with hybrid push\&pull enabled, a push/pull batch size of $500/1$, a batch timeout of 10 ms, and an affinity-function pool size of $32$. Unlike the LLM instantiation, requests are short and served in a few milliseconds. Thus, instances were configured to pull a single request at a~time. %

\subsubsection{Methodology}
We model this experiment after Palette~\cite{10.1145/3552326.3567496}, porting the Social Network application to \toolname{}. In this experiment, we preloaded the MongoDB backend with the socfb-Reed98 social graph~\cite{reed} (\(962\) users) and generated \(20\) posts per user; each post carried a random text of \SI{64}{\byte}--\SI{1}{\kibi\byte}, and \(1\)--\(5\) media attachments, whose sizes followed a normal distribution (\(\mu = \SI{1}{\mebi\byte}\), \(\sigma = \SI{2}{\mebi\byte}\)) clamped to [\SI{1}{\kibi\byte}, \SI{8}{\mebi\byte}]. 
Each simulated user interaction issued a request chain. The latter consisted of a \texttt{ReadHomeTimeline} or \texttt{ReadUserTimeline} request (split evenly by user, sampling users from a Zipf distribution with \(s = 0.9\)), returning ten post identifiers. Each post was then resolved with a \texttt{GetPost} request, followed by one \texttt{GetMedia} request per attached media. Each API call is independently routed. \toolname{} handled all four request types and performed cache-affinity routing for \texttt{GetPost} and \texttt{GetMedia}. 
Request chains were generated at a constant rate of $16$ per second for \SI{600}{\second} after a \SI{60}{\second} warm-up. 
\revlabel{R2.Q6}%
\rev{We measure request chain latency from its scheduled arrival time to the completion of the entire chain. \textit{Time-to-first-byte (TTFB)} is measured per request at the scheduler, starting immediately after backend selection and ending when the backend's response becomes available for forwarding to the client.}
We repeated this experiment five times.

\paragraph{Implementation}
To integrate Social Network with \toolname{}'s push and pull interfaces, we fused the \texttt{ReadHomeTimeline}, \texttt{UserTimeline}, and \texttt{PostStorage} services of the original application into a single function. The latter remained integrated with the other microservices of the application (i.e., \texttt{MediaFrontend}) and the original Redis and MongoDB instances.
Each function instance maintains two in-process LRU caches, one for posts and one for images, replacing the original application's shared Memcached cache and making cached state instance-local. Routing decisions therefore determine cache reuse. On a cache hit, the instance serves the request directly; on a miss, it retrieves the object from the underlying service (Redis for timelines, MongoDB for posts, and \texttt{MediaFrontend} for images) and inserts it into the local cache. Instances report cache load and eviction events over HTTP to \toolname{}, which forwards them to the affinity function.
For \texttt{GetPost} and \texttt{GetMedia}, the affinity function selects the least-loaded instance holding the requested object, favoring cache reuse while falling back to load balancing above a configurable load threshold. If no eligible instance holds the object, pure least-loaded routing is used. \texttt{ReadHomeTimeline} and \texttt{ReadUserTimeline} requests lack a cacheable object identifier and are always load-balanced.

\subsubsection{Results}
We deploy four serving function instances behind \toolname{} and compare cache-affinity routing against round-robin, the cache-agnostic default of a serverless scheduler in the absence of affinity information. Round-robin is also implemented as an affinity function.
We varied the per-instance LRU capacity of both the image and post caches from $64$ to $1024$ objects to study the interaction between routing policy and cache capacity.

\begin{figure}[t]
    \centering
    \includegraphics[width=0.83\linewidth]{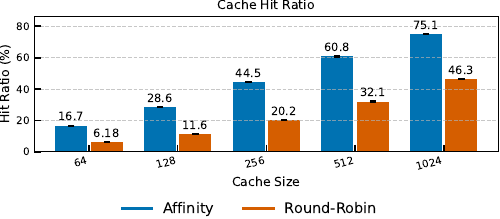}
    \caption{Cache hit ratio across routing policies and per-instance cache capacities, under the Social Network workload.}
    \label{fig:sn-hitratio}
\end{figure}

\begin{figure}[t]
    \centering
    \includegraphics[width=0.83\linewidth]{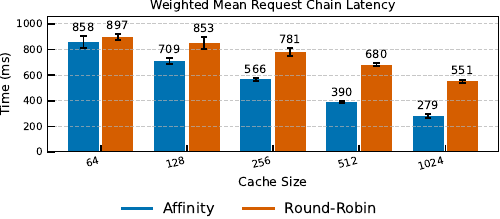}
    \caption{Mean request chain latency by routing policies and per-instance cache capacities for the Social Network workload. Means weighted by request count across runs.}
    \label{fig:sn-latency}
\end{figure}

\begin{figure}[t]
    \centering
    \includegraphics[width=0.83\linewidth]{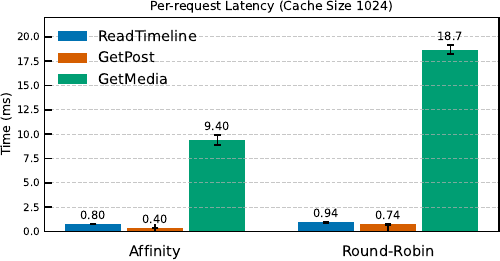}
    \caption{Mean per-request latency by request type at the largest cache capacity (1024 objects), under the Social Network workload.}
    \label{fig:sn-phase}
\end{figure}

Affinity routing achieves $1.6$--$2.7\times$ the cache-hit ratio of round-robin across cache sizes (Figure~\ref{fig:sn-hitratio}).
As a consequence, affinity matches the cache-hit ratio of round-robin using only a quarter of the cache capacity, which corresponds to the four function instances deployed. 
This reflects the fact that round-robin distributes requests uniformly, so copies of the same object may end up on multiple instances, whereas affinity concentrates each object on a single instance.
In fact, at $256$ objects, it reaches $44.5\%$ cache-hit ratio, comparable to round-robin at $1024$ ($46.3\%$). 
This directly translates into end-to-end latency improvements over round-robin (Figure~\ref{fig:sn-latency}). Affinity routing reduces mean request chain latency as the cache grows larger, and the advantage over round-robin widens with capacity, from a $16.9\%$ reduction at $128$ objects to $49.4\%$ at $1024$. %
At $64$ objects, the latency advantage is limited, %
with affinity routing reducing latency only by $4.35\%$ with respect to round-robin, as the cache is too small for locality to translate into substantial hit-rate gains.
As shown in Table~\ref{tab:sn-latency}, affinity routing also reduces tail latency as cache capacity increases, though less markedly ($8.94\%$ reduction at p99 for the largest capacity). As such, the tail is dominated by request chains with many media attachments that accumulate residual cache misses.
Figure~\ref{fig:sn-phase} decomposes latency by request type at the largest cache capacity. Affinity routing reduces \texttt{GetMedia} latency by $49.7\%$ and \texttt{GetPost} by $45.95\%$ with respect to round-robin. The trade-off is a $15\%$ higher LIR than round-robin, in exchange for substantially greater cache locality.

\begin{figure}[t]
    \centering
    \includegraphics[width=0.83\linewidth]{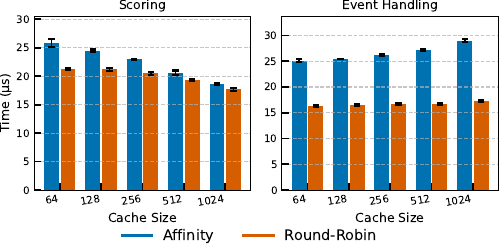}
    \caption{Per-call affinity function cost (scoring and event handling) across cache capacities, under the Social Network workload.}
    \label{fig:sn-timing}
\end{figure}

\paragraph{Runtime Overhead} Both routing policies are implemented as affinity functions, so we analyze the cost of each on the control plane. Their cost is negligible on this workload (Figure~\ref{fig:sn-timing}), as scoring and event handling take $16$--$29~\mu$s per call, against a per-request TTFB of $9$--$24$~ms averaged over all request types (Table~\ref{tab:sn-latency}). This is over an order of magnitude cheaper than the LLM inference scenario (Section~\ref{subsec:overhead_llm}), where scoring is dominated by prompt tokenization; here the affinity functions key on object identifiers directly, requiring no further processing. 
This shows that the overhead of the abstraction depends on the complexity of the underlying affinity logic, rather than on the pluggable cache-affinity mechanism itself.

\begin{table}[t]
    \centering
    \footnotesize
    \setlength{\tabcolsep}{3.5pt}
    \caption{\rev{Social Network performance across cache capacities. Latency percentiles  refer to complete request chains, while TTFB is measured per individual request. A~=~affinity, RR~=~round-robin. Means are $M \pm SD$ across runs.}}
    \begin{tabular}{llccccc}
        \toprule
        \textbf{Cap.} & \textbf{Pol.} & \textbf{p50 (ms)} & \textbf{p90 (ms)} & \textbf{p99 (ms)} & \textbf{TTFB (ms)} & \textbf{LIR} \\
        \midrule
        \multirow{2}{*}{64}   
            & A  & $836.6$ & $1602.6$ & $1953.8$ & $23.1 \pm 1.1$ & $1.08 \pm 0.01$ \\
            & RR & $946.2$ & $1608.7$ & $1914.9$ & $24.0 \pm 0.6$ & $1.00 \pm 0.00$ \\
        \midrule
        \multirow{2}{*}{128}  
            & A  & $576.5$ & $1464.3$ & $1773.6$ & $19.5 \pm 0.6$ & $1.05 \pm 0.04$ \\
            & RR & $846.3$ & $1562.6$ & $1883.1$ & $23.0 \pm 1.1$ & $1.00 \pm 0.00$ \\
        \midrule
        \multirow{2}{*}{256}  
            & A  & $370.7$ & $1397.8$ & $1768.4$ & $16.1 \pm 0.2$ & $1.10 \pm 0.03$ \\
            & RR & $707.6$ & $1477.6$ & $1816.6$ & $21.2 \pm 0.6$ & $1.00 \pm 0.00$ \\
        \midrule
        \multirow{2}{*}{512}  
            & A  & $76.9$  & $1198.1$ & $1637.4$ & $11.7 \pm 0.2$ & $1.16 \pm 0.07$ \\
            & RR & $558.6$ & $1370.1$ & $1762.3$ & $18.8 \pm 0.1$ & $1.00 \pm 0.00$ \\
        \midrule
        \multirow{2}{*}{1024} 
            & A  & $45.6$  & $980.5$  & $1553.4$ & $8.7 \pm 0.3$  & $1.15 \pm 0.07$ \\
            & RR & $409.3$ & $1265.7$ & $1706.0$ & $15.6 \pm 0.4$ & $1.00 \pm 0.00$ \\
        \bottomrule
    \end{tabular}
    \label{tab:sn-latency}
\end{table}

\subsection{FaaSKeeper}
We evaluate \toolname{}'s hybrid push\&pull scheduling model by instantiating it for FaaSKeeper~\cite{10.1145/3625549.3658661}.

\subsubsection{Experimental Setup}
We deployed \toolname{} on AWS in the \texttt{us-east-1} region. The load generator and \toolname{} ran on two distinct EC2 instances (\texttt{c6i.large} and \texttt{c6i.xlarge}, respectively). The FaaSKeeper function was deployed on AWS Lambda in the same region with \SI{3008}{\mega\byte} of memory.
We evaluated two scheduling configurations of \toolname{}: \textit{HybridPush\&Pull} and \textit{Only Push}. 
The latter disables the pull path, reducing \toolname{} to the invocation model of conventional FaaS. This corresponds to static batching at the scheduling layer.
For \textit{HybridPush\&Pull}, \toolname{} was configured with a push/pull batch size of $64/1$, a batch timeout of \SI{10}{\milli\second}, and an affinity-function pool size of $4$. For \textit{Only Push}, we varied the push batch size according to the experiment.

\subsubsection{Methodology}
We use the \texttt{writer} function from FaaSKeeper, which locks the target node, assigns it a system counter, and enqueues the update.
The workload consisted of $64$ concurrent clients, each bound to its own node path, issuing \texttt{set\_data} requests with a fixed \SI{64}{\kibi\byte} payload to the \texttt{writer}. The arrival rate is constant and ranges from $70$ to $140~\text{req/s}$, with each run lasting \SI{60}{\second}. Each client issues requests at a fixed rate, independently of request completion. To isolate the effect of scheduling, we fixed the maximum number of function instances to one, so that auto-scaling does not confound the comparison.
As the \texttt{writer} requires strict FIFO ordering across clients that touch the same path, we verified that this ordering was maintained in every run.
We repeated this experiment ten times.

\paragraph{Implementation}
We extended the \texttt{writer} function with the \toolname{} push\&pull interface. FaaSKeeper guarantees that the requests of a single client are never reordered, so overlapping them is not admissible. We preserved this guarantee at two levels. First, we implemented a sticky-session affinity function that pins requests of a client to the same instance for the lifetime of that session. We supported this by extending the host state interface with an atomic \texttt{test\_and\_set} primitive, in order to avoid race conditions.
Second, as \toolname{} already preserves the arrival order of requests within each per-instance queue after scoring, we modified the \texttt{writer} so that requests from different clients execute concurrently, while requests from the same client remain strictly serialized, overlapping the I/O-bound phases of the write path across clients.

\subsubsection{Results}
\begin{figure}
	\centering
	\includegraphics[width=0.85\linewidth]{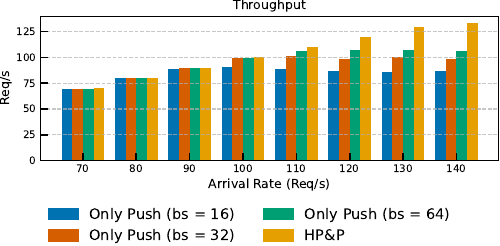}
	\caption{Writer throughput across batching strategies and arrival rates.}
	\label{fig:faaskeeper_t}
\end{figure}

\begin{figure}
	\centering
	\includegraphics[width=0.90\linewidth]{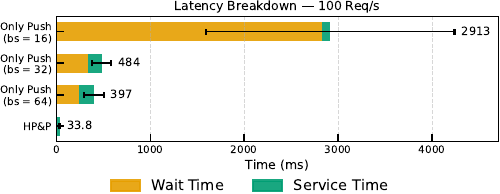}
	\caption{Latency for the writer function across batching strategies at $100~\text{req/s}$.}
	\label{fig:faaskeeper_lat}
\end{figure}

We compare \textit{HybridPush\&Pull} against \textit{Only Push} with batch sizes of $16$, $32$, and $64$. 
We consider the \texttt{writer} function and first examine throughput (Figure~\ref{fig:faaskeeper_t}).
We define saturation as the arrival rate beyond which throughput no longer tracks the target rate.
Since requests are generated at a fixed rate with an open-loop generator, queuing delays do not directly affect the arrival rate of subsequent requests. 
Indeed, as the arrival rate approaches the sustainable service rate, queuing delays can increase substantially without affecting throughput, while directly increasing end-to-end latency.
\textit{HybridPush\&Pull} sustains the target rate up to $130~\text{req/s}$, saturating at $140~\text{req/s}$. 
\textit{Only Push} saturates earlier, at $90~\text{req/s}$ for batch size $16$ and $110~\text{req/s}$ for batch sizes $32$ and $64$. 
Its maximum achieved throughput increases with batch size ($91.1$, $100.9$, and $107.6~\text{req/s}$ for batch sizes $16$, $32$, and $64$), but even at $64$ it remains $19.34\%$ below the peak sustained by \textit{HybridPush\&Pull} ($133.4~\text{req/s}$). Larger batches thus improve the throughput of \textit{Only Push}, but do not close the gap.
The cause of this becomes evident when decomposing end-to-end latency into wait and service time (Figure~\ref{fig:faaskeeper_lat}). 
\textit{Only Push}, which supports only static batching, cannot supply new work when capacity frees during a batch, leaving subsequent requests queued at the scheduler. 
This translates into wait times that dominate end-to-end latency, and that intensify as the batch size decreases and the arrival rate grows. 
At $100~\text{req/s}$, \textit{HybridPush\&Pull} reduces wait time by $99.1\%$ compared to \textit{Only Push} with a batch size of 64 ($2.3$ vs. $243.5~\text{ms}$), and the penalty of a small batch is an order of magnitude larger ($2823.8~\text{ms}$ at batch $16$).
In contrast, \textit{HybridPush\&Pull} keeps wait time at $1.5$--$2.3~\text{ms}$ up to $100~\text{req/s}$ and roughly $12~\text{ms}$ up to $130~\text{req/s}$, by pulling new requests as capacity becomes available.

\begin{figure*}
	\centering
	\includegraphics[width=0.80\linewidth]{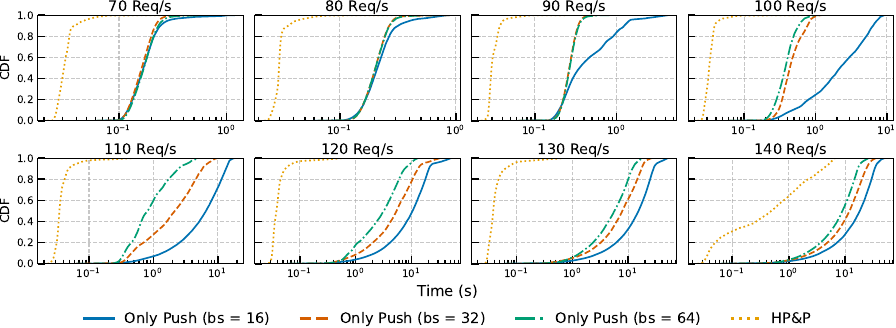}
	\caption{ECDF of end-to-end latency for the writer function across batching strategies and arrival rates.}
	\label{fig:faaskeeper_ecdf}
\end{figure*}

Service time is affected too. \textit{Only Push} fills the available execution slots, but requests from the same client are serialized; when a batch is unevenly distributed across sessions, this leaves slots idle and delays the next batch. 
\textit{HybridPush\&Pull} instead fills freed slots with requests from other sessions while preserving per-session ordering. 
As a result, service time under \textit{HybridPush\&Pull} grows only $1.21\times$ between $70$ and $130~\text{req/s}$, whereas \textit{Only Push} at batch size $64$ degrades by $3.9\times$ over the same range.
At $100~\text{req/s}$, this amounts to a $79.5\%$ lower service time for \textit{HybridPush\&Pull} compared to \textit{Only Push} at batch size $64$ ($31.5$ vs. $153.5~\text{ms}$).
\revlabel{R2.Q2}%
\rev{Combining both effects, \textit{HybridPush\&Pull} keeps mean end-to-end latency below $50~\text{ms}$ (with a median below $40~\text{ms}$) up to $130~\text{req/s}$.}
\rev{Compared to the best \textit{Only Push} configuration at each arrival rate, the mean latency reduction increases from $80.5\%$ at $70~\text{req/s}$ to $91.5\%$ at $100~\text{req/s}$, with p99 reductions of $74.8\%$ and $91.5\%$, respectively.}
\rev{Up to $130~\text{req/s}$, \textit{HybridPush\&Pull} maintains a narrow, low-latency distribution, whereas the distributions of \textit{Only Push} progressively widen and shift right, regardless of the batch size} (Figure~\ref{fig:faaskeeper_ecdf}).
Finally, all configurations completed every request successfully and exhibited zero FIFO violations, confirming that the gains of \textit{HybridPush\&Pull} do not come at the expense of the ordering guarantees required by FaaSKeeper.

\paragraph{Compatibility and Scheduling Benefits} Performance aspects aside, these results show two further implications. First, the same function implementation was used across both scheduling strategies, with pulling enabled in the function itself.
Under \textit{Only Push}, the pull path is simply never exercised. Thus, the hybrid push\&pull scheduling model preserves standard FaaS invocation semantics and remains compatible with functions that do not use pulling.
Second, its benefits derive not only from reducing wait times, but also from keeping available concurrency continuously utilized by filling execution slots as soon as they become available and adapting to the incoming workload, thus enabling near-continuous resource utilization.

\section{Related Work}
\label{sec:related_work}
\paragraph{Serverless Scheduling and Cache Affinity}
While prior work explores locality‑aware scheduling for serverless environments, ranging from simple warm/cold routing~\cite{10.1145/3502181.3531459} and load‑aware hybrid schedulers~\cite{10.1145/3542929.3563468} to scheduling on harvested resources~\cite{10.1145/3477132.3483580}, these approaches focus on invocation‑level locality and cold‑start mitigation rather than on fine‑grained data or cache affinity. 
\revlabel{R1.1}%
Hiku~\cite{11044798} \rev{proposes a pull-based scheduling algorithm for serverless computing in which workers advertise the availability of idle function instances. Workers are prioritized by their number of active connections as a proxy for load.}
\rev{However, its pull mechanism relies on idle instances and does not support fractional availability through continuous work admission. In contrast,} \toolname{} \rev{allows active instances to pull additional requests based on their remaining execution capacity, without waiting for previously admitted requests to complete.}
\rev{This allows instances to make local admission decisions without requiring the control plane to continuously track their remaining execution capacity.}
\rev{This distinction is crucial for LLM inference, where continuous batching allows serving instances to admit new requests while processing previous ones.}
\rev{Further, Hiku considers function locality in terms of the availability of warm function instances on a worker, but it does not account for request-specific cache affinity.}
\rev{Our cache affinity model differs from prior work by explicitly quantifying partial cache reuse under evictions,} whereas Palette~\cite{10.1145/3552326.3567496}, Lambdata~\cite{9284203}, and Cloudburst~\cite{10.14778/3407790.3407836} rely on coarse-grained locality hints or node-level co-location, and systems such as OFC~\cite{10.1145/3447786.3456239} and Faa\$T~\cite{10.1145/3472883.3486974} optimize caching without modeling fine-grained cache affinity in the scheduler.

\paragraph{Serverless LLMs}
A large body of work on serverless LLM inference focuses on reducing cold-start latency. ServerlessLLM~\cite{fu2024serverlessllm} employs multi-tier checkpoint loading with locality-aware scheduling, while $\lambda$Scale~\cite{yu2026lambdascaleenablingfastscaling} leverages RDMA for fast model multicast and distributed execution. Other systems further optimize model distribution, worker allocation, and runtime initialization~\cite{lou2025hydraserveminimizingcoldstart,10.1145/3669940.3707285}. In contrast, we assume warm instances and focus on scheduling and routing during steady-state serving.
Recent work also explores prefill-decode (PD) disaggregation. ServerlessPD~\cite{11169657} enables zero-copy KV-cache transfer via RDMA-based remote forking, while DeepServe~\cite{10.5555/3768039.3768043} combines PD disaggregation with heuristic locality-aware scheduling. Conversely, our scheduler tracks precise KV-cache block state, enabling fine-grained affinity scoring without relying on approximations.
Several systems address KV-cache management and scheduling. Tangram~\cite{zhu2025tangramacceleratingserverlessllm} focuses on parameter-level affinity, while others target resource sharing and cache management at different granularities~\cite{xu2025resourceefficientserverlessllminference,sui2025serverlessloraminimizinglatencycost,10.1145/3795154.3795359}. Additional works address mixture-of-experts serving and deployment optimization~\cite{11044553,liu2025remoeefficientlowcostmoe}.
Finally, prior work explores auto-scaling and parallelism, including monitoring-driven scaling~\cite{huang2024enovaautoscalingcosteffectivestable} and pipeline-based execution strategies~\cite{liu2025pipeboostresilientpipelinedarchitecture,lin2025flexpipe}.
Our work differs in combining hybrid push\&pull scheduling with precise, eviction-aware KV-cache affinity, within a general model that extends beyond LLM serving to other stateful serverless workloads.

\paragraph{LLM Serving} Modern inference engines maximize single-node throughput via continuous batching, block-addressable KV-cache management, and structured prefix caching~\cite{10.1145/3600006.3613165, zheng2024sglang}. To handle multi-iteration decoding, schedulers introduce iteration-level execution, chunked prefills, and token-based fairness~\cite{280922, agrawal2024taming, sheng2024fairness}. To mitigate prefill-decode interference, recent systems physically disaggregate these phases across separate resources. For instance, DistServe~\cite{10.5555/3691938.3691949} co-optimizes placement under strict SLOs, while Splitwise~\cite{patel2024splitwise}, TetriInfer~\cite{hu2024inference}, and DéjàVu~\cite{strati2024d} optimize asynchronous transfers and microbatch streaming. At the cluster scale, production deployments increasingly rely on orchestration frameworks like NVIDIA Dynamo~\cite{Pei2026ai} and Kubernetes-native llm-d~\cite{llmd} for intelligent phase routing. These are supported by advanced KV-cache infrastructure, utilizing Mooncake's~\cite{305212} disaggregated memory pools and NVIDIA's NIXL~\cite{githubGitHubAidynamonixl} for wire-speed cross-node KV transfers. Finally, to optimize multi-turn context reuse, systems employ hierarchical prefetching, selective offloading, and distributed prompt-aware routing~\cite{gao2024cost, lee2024infinigen, srivatsa2024preble}. In contrast to disaggregated architectures dependent on network-heavy KV transfers or macro-level load balancing, \toolname{} couples fine-grained KV-block affinity with pull-based worker execution to minimize data movement.

\section{Discussion}
\label{sec:limitations}
\revlabel{R1.5} %
\toolname{} \rev{focuses on steady-state scheduling and routing across warm instances rather than instance provisioning or cold-start mitigation.}
\rev{Its primitives operate on available instances, independently of how they are initialized.}
\rev{Our LLM inference and Social Network experiments} (Sections~\ref{sec:eval} and~\ref{subsec:social}) \rev{hence use pre-initialized function instances to isolate the effects of hybrid push\&pull scheduling and cache-affinity routing. Similarly, the scaling experiment} (Section~\ref{subsubsec:scaling}) \rev{uses pre-allocated instances, with scaling affecting only their inclusion in the routing pool.}
\rev{These experiments do not capture the startup latency and resource costs of provisioning new instances. Reducing these costs is orthogonal to the scheduling and routing mechanisms proposed by} \toolname{}. \rev{Their impact could be mitigated through prewarming or execution environment optimizations} (Section~\ref{sec:related_work}).

\section{Conclusion}
\label{sec:conclusion}
We introduced \toolname{}, a scheduling framework that enables continuous resource utilization and state-aware request placement through hybrid push\&pull scheduling and pluggable cache-affinity routing, while preserving traditional FaaS invocation semantics and keeping the scheduler workload-agnostic.

We evaluated \toolname{} on LLM inference, demonstrating that the proposed primitives substantially reduce time-to-first-token and queuing delays, while increasing resource utilization.
Further, we instantiated it for a social network microservice and a serverless coordination service, using different application-specific affinity functions.
\revlabel{R4.1}%
\rev{The results indicate that both primitives generalize across different stateful applications, with workload-specific behavior defined by the application itself rather than encapsulated in a specialized control plane.}

\rev{In conclusion,} \toolname{} \rev{demonstrates that efficiently executing stateful workloads does not always require specialized platforms tailored to application-specific logic. What traditional FaaS platforms lack is control-plane visibility across function instances and mechanisms that allow those instances to actively participate in work admission.}
\rev{By providing these capabilities through reusable scheduling primitives,} \toolname{} \rev{shows that it is possible to extend existing FaaS systems with continuous resource utilization and state-aware routing, while preserving FaaS semantics at negligible control-plane overhead.}

\section*{Data Availability}
\revlabel{R2.G2}%
\rev{The experimental artifacts and data used in this study are available at}
\url{https://doi.org/10.5281/zenodo.25283610}.

\section*{Declaration of Competing Interest}
The authors declare that they have no known competing financial interests or personal relationships that could have appeared to influence the work reported in this paper.

\section*{CRediT authorship contribution statement}
\textbf{Valerio Besozzi:} Conceptualization, Methodology, Investigation, Writing -- original draft.
\textbf{Marcin Copik:} Conceptualization, Methodology, Investigation, Writing -- review \& editing.
\textbf{Tiancheng Chen:} Investigation, Validation, Writing -- review \& editing.
\textbf{Patrizio Dazzi:} Supervision, Writing -- review, Funding acquisition.
\textbf{Marco Danelutto:} Supervision, Writing -- review.
\textbf{Torsten Hoefler:} Supervision, Conceptualization, Writing -- review, Funding acquisition, Project administration.

\section*{Acknowledgments}
This work has been partially funded by the NOUS (A catalyst for EuropeaN ClOUd Services in the era of data spaces, high-performance and edge computing) HORIZON-CL4-2023-DATA-01-02 project, Grant Agreement No. 101135927, and by the ERC PSAP project, Grant Agreement No. 101002047. We thank the Swiss National Supercomputing Centre (CSCS) for providing computational resources and technical support.

\section*{Declaration of Generative AI and AI-Assisted Technologies}
During the preparation of this work the authors used Claude, ChatGPT, and Gemini in order to improve the language and structure of the manuscript. These tools were also used to assist with software development and code review. The authors reviewed and verified the outputs of these tools and take full responsibility for the content of the publication.

\end{document}